\documentclass[%
 aip,
 amsmath,amssymb,
 reprint,%
]{revtex4-1}

\usepackage{graphicx}% Include figure files
\usepackage{dcolumn}% Align table columns on decimal point
\usepackage{bm}% bold math
\usepackage[utf8]{inputenc}
\usepackage[T1]{fontenc}
\usepackage{mathptmx}
\usepackage{etoolbox}

\graphicspath{{./figs/}}
\usepackage{xcolor,lipsum,colortbl}
\usepackage{xcolor,colortbl}
\usepackage{diagbox}
\usepackage{bbold}
\definecolor{olive}{rgb}{0.55, 0.71, 0.0}
\definecolor{amber}{rgb}{1.0, 0.50, 0.0}
\definecolor{debir}{rgb}{0.84, 0.04, 0.33}
\definecolor{maroon}{cmyk}{0,0.87,0.68,0.32}
\usepackage{geometry}
\usepackage{mhchem}
\usepackage{xspace}
\usepackage{mathrsfs}
\usepackage{dsfont}
\usepackage{marginnote}
\usepackage{caption}
\usepackage{subfig}
\usepackage{float}
\usepackage{hyperref}
\newcommand{\modn}{\texttt{matminerTL}\xspace}
\newcommand{\mpdata}{\texttt{mp-all-20181018}\xspace}
\newcommand{\dieldata}{\texttt{dielectric$\_$constant}\xspace}
\newcommand{\eformdata}{\texttt{expt$\_$formation$\_$enthalpy}\xspace}
\newcommand{\eformkings}{\texttt{expt$\_$formation$\_$enthalpy$\_$kingsbury}\xspace}
\newcommand{\egapkings}{\texttt{expt$\_$gap$\_$kingsbury}\xspace}
\newcommand{\metaldata}{\texttt{matbench$\_$expt$\_$is$\_$metal}\xspace}
\newcommand{\superhard}{\texttt{brgoch$\_$superhard$\_$training}\xspace}
\newcommand{\castelli}{\texttt{castelli$\_$perovskites}\xspace}
\newcommand{\jarvis}{\texttt{jarvis$\_$dft$\_$3d}\xspace}
\newcommand{\aflow}{\texttt{AFLOW}\xspace}

\usepackage{xr}
\usepackage{cleveref}
\usepackage{soul}   %Highlighting text
\definecolor{aqua}{rgb}{0.0, 1.0, 1.0}
\usepackage{booktabs}
\usepackage{multirow}
\usepackage{array}

\makeatletter
\def\@email#1#2{%
 \endgroup
 \patchcmd{\titleblock@produce}
  {\frontmatter@RRAPformat}
  {\frontmatter@RRAPformat{\produce@RRAP{*#1\href{mailto:#2}{#2}}}\frontmatter@RRAPformat}
  {}{}
}%
\makeatother
\begin{document}

\preprint{AIP/123-QED}

\title[]{Transfer learning of superhard to flexible wide band gap inorganic materials}
% Force line breaks with \\
\author{Roopshree Banchode}
\affiliation{ 
\'{E}cole Centrale School of Engineering, Mahindra University, Hyderabad 500043, India%\\This line break forced with \textbackslash\textbackslash
}%
\author{Swayam Mohta}%
\affiliation{ 
\'{E}cole Centrale School of Engineering, Mahindra University, Hyderabad 500043, India%\\This line break forced with \textbackslash\textbackslash
}%

\author{Raghunathan Ramakrishnan}%
\email{ramakrishnan@tifrh.res.in}
\affiliation{ 
Tata Institute of Fundamental Research, Hyderabad 500046, India%\\This line break forced with \textbackslash\textbackslash
}%

\author{Shampa Raghunathan}
 \email{shampa.raghunathan@mahindrauniversity.edu.in.}
\affiliation{ 
\'{E}cole Centrale School of Engineering, Mahindra University, Hyderabad 500043, India%\\This line break forced with \textbackslash\textbackslash
}%

\date{\today}% It is always \today, today,

\begin{abstract}
Wide band gap (WBG) and emerging ultra-wide band gap (UWBG) semiconductors are transforming modern power electronics by surpassing the silicon limit.
Potential candidate search is time-consuming and computationally demanding.
The ${matminer}$ library, a reliable source for data mining and
feature engineering for materials informatics, was made compatible for transfer learning ({\texttt{TL}}) framework.
Our \modn model was developed using a dense feed-forward deep neural network trained via an unsupervised autoencoder with the Materials Project dataset.
Combining data-driven analyses with machine learning algorithms, we fine-tuned the optimized neural architecture with task-specific prediction heads (regression and classification) to capture diverse properties, such as, thermodynamic formation energy, electronic band gap, and mechanical bulk and shear moduli, across multiple datasets.
Presently, \modn can use hybrid feature set by complementing compositional features with structural features, like, radial distribution function (RDF), FingerPrint (FP), and 
Smooth Overlap of Atomic Positions (SOAP).
Prediction accuracies were compared with the
conventional Random Forest and XGBoost models.
By limiting our potential candidate search to stable (U)WBG ternary materials
from mechanical hardness to softness we isolated materials systems, like, B-C-N, Mg-Si-N, K-Mg/Zn/Te-F, and K-Ca-Cl/Br with satisfactory prediction accuracies.
We further validated these materials using density functional theory (DFT)-based structure optimization, and phonon calculations. 
We then classified them by their ductility and brittleness measures along with their thermodynamic stability assessment on the convex hull.
Through this systematic validation approach, we demonstrated that \modn delivers robust, scalable predictions.
\end{abstract}

\maketitle

 \section{\label{sec:intro}Introduction:}
Wide band gap (WBG) and ultra-wide band gap (UWBG) technology is widely applied in
power electronics \& energy systems fabricated with high-performance materials
for high-temperature applications\cite{woo2024wide, zhang2022multidimensional}.
WBG semiconductors are extensively used for manufacturing of solar panels, converters, electric vehicle (EV) chargers, telecommunication devices, renewable energy storage devices, piezoelectrics and optoelectronics, making them not only
sustainable but significantly energy efficient \cite{ravindran2025overview, woods2020wide}.
Starting from a baseline around 1.1--1.4 eV occupied by silicon (1.12 eV\cite{klimm2014electronic})
and gallium arsenide
 \begin{figure}[H]
     \includegraphics[width=0.99\linewidth,angle=0]{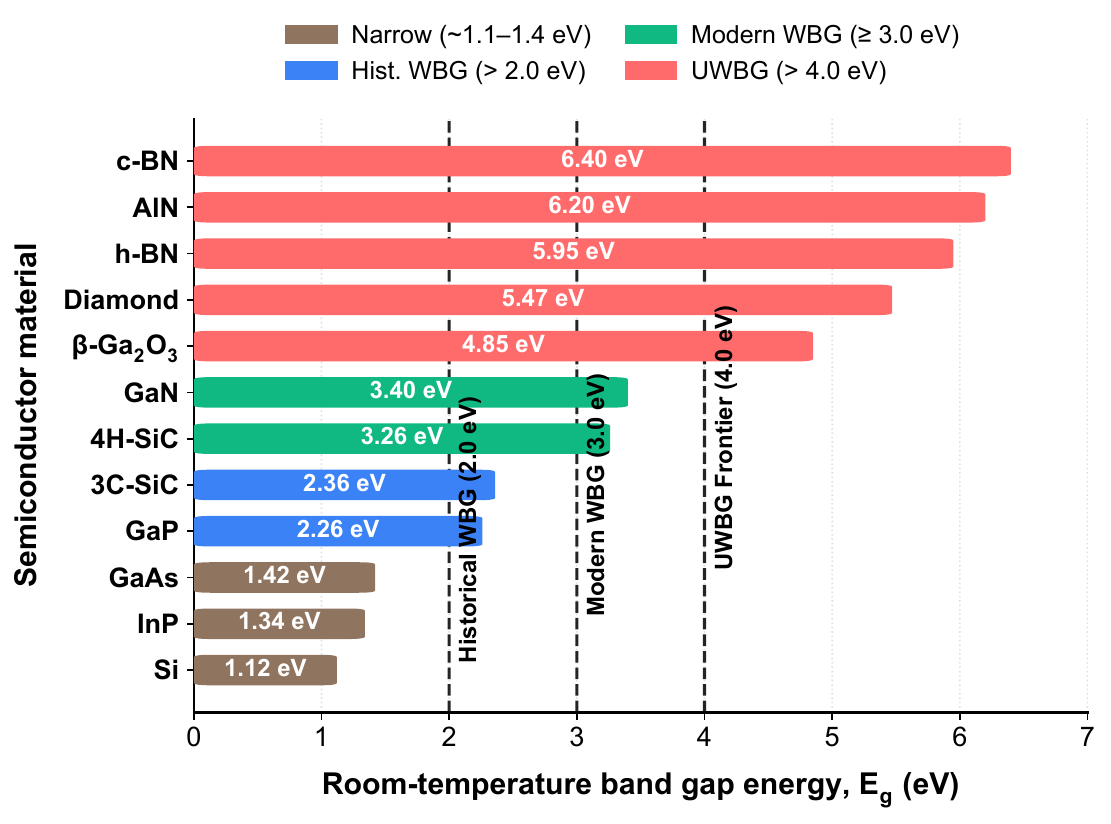}
 \caption{\label{fig:wbginto}
 Evolution of semiconductor band gaps: From narrow-band gap
     ($\sim~$1.1 eV) to UWBG (> 4.0 eV)
 }
 \end{figure}
\noindent (1.42 eV\cite{blakemore1982semiconducting}), the semiconductor band gap spectrum
(Figure \ref{fig:wbginto}) expands upward past early visible-light
compounds (> 2.0 eV\cite{woods2020wide}) to reach the modern WBG
regime at 3.0 eV and above, before extending
into the UWBG frontier exceeding
3.4--4.0 eV \cite{varley2022wide,he2020comparison,tsao2018ultrawide}.

UWBG devices thrive in harsh environments (high voltage, high temperature), required in aerospace, geothermal and defense equipment \& operations, owing to their robust, durable, and radiation-hardened properties.
Materials like GaN are widely used for UV light-emitting diodes (LEDs), transport electronics, photodetectors and blue lasers\cite{kaplar2015ultra, keshmiri2020current, wong2021ultrawide}.
WBG is associated with rapid switching frequency, larger life span, better electron saturation levels, controlled heat dissipation and reduced leakage current thereby, promoting ``cleaner'' power and reduced response time
\cite{zhang2025wide}. 
Materials possessing hardness $\ge$ 40 GPa on the Vickers hardness scale are termed as ``superhard'' \cite{chen2021machine, yeung2016ultraincompressible}.
New-age flexible electronics such as wearable devices and implants \cite{byun2019mechanically} to superhard materials used for abrasion-resistant coatings and cutting tools can be optically enhanced by tuning band-gap valence-electron concentration \cite{jaiswal2020advent}. 
Given the demand for sustainable energy, high-power electronics will play a significant role in our lives, supporting energy security and aiding the transition towards renewable solutions \cite{zhang2025wide, ballestin2021role}.

Engineering in materials science intrinsically requires skimming through vast electronic and chemical properties for potential device fabrication. 
Recent advances in computational  machine learning (ML) algorithms and expansion of robust
computing resources offers a promising avenue for accelerating the discovery process (i) by effectively navigating the vast chemical compound space (CCS) to identify materials with desired operational properties, and (ii) by generating novel
computational data\cite{zhang2026accelerating}.
Predictive modeling using desired labels, such as mechanical and electronic properties, can limit the desired CCS. 
Traditional methods for assessing desired properties, including experimental measurements and standard density functional theory (DFT) calculations, are labor-intensive and computationally expensive. Such models are also found to be dataset-sensitive--feature-space- and label-dependent\cite{balasubramanian2025data}, limiting their scalability for large-scale material screening.

A transfer learning (TL) approach composed of artificial intelligence (AI) tasks can be implemented in advanced materials science to overcome the ``small data''
problem--where high-quality experimental data is limited, expensive, or time-consuming to obtain.
By leveraging knowledge from large, pre-existing coarse datasets (source task) and applying it to smaller, property-specific datasets (target task), TL can significantly accelerate materials discovery and property prediction\cite{gupta2021cross}.
TL approaches mainly include ML techniques by which the pretrained source model is used to fine-tune\cite{casillas2024evaluating,grandel2026targeted} weights for the new smaller dataset, extract features from the new dataset, or layers of the pretrained network are ``frozen'' to preserve learned features, focusing training only on the new output head. Chemical databases offer multitudes of data encompassing structural, compositional, and
thermodynamic information which can be utilized for pretraining foundational materials models \cite{pyzer2025foundation}.

Materials Project (MP)\cite{jain2013commentary} dataset formulated on benchmarked DFT data for inorganic materials, is widely used for AI applications in advanced functional materials. \citeauthor{goodall2020predicting} developed the MatBench benchmark, including \metaldata, and used Random Forest models for metallicity prediction and appreciable uncertainty estimation.
\citeauthor{ward2016general} extracted data from open quantum materials database (OQMD)\cite{kirklin2015open} and performed deep learning using partitioning scheme to predict distinct properties from flexible inputs for crystalline and amorphous materials.
Similar recent studies
\cite{gupta2021cross,
jha2019enhancing,
feng2021application,
radova2025fine}
have adopted a TL approach to build foundational
models using standard datasets from MP, OQMD, Automatic FLOW
for Materials Discovery (AFLOW)\cite{curtarolo2012aflow,clement2020benchmark} and
Joint Automated Repository for Various Integrated Simulations
(JARVIS)\cite{choudhary2020joint}. 
The workflow comprises pre-training deep learning models with appropriate feature extraction like ElmNet \cite{jha2018elemnet} on formation energies,
ROOST \cite{goodall2020predicting} on stoichiometry, followed by fine-tuning on smaller experimental datasets to optimize a multi-tasking transfer-learning algorithm for target property prediction. 
This methodology promotes downstream property prediction for targets like band gap \cite{yang2021rapid},
elastic moduli \cite{liu2019transfer},
density of states \cite{kong2022density},
high-temperature \cite{hong2022melting},
high-entropy \cite{wen2019machine}
species discovered by accelerated discovery processes.  
However, major setbacks have emerged, especially surrounding the size of the (source) training dataset, feature selection, and extraction.
For example, models trained on formation energy in MP dataset may not
transfer precisely for surface-related properties \cite{jha2019enhancing}. 
Moreover, datasets such as MP, OQMD, and AFLOW employ distinct DFT calculation settings and Hubbard U parameterization schemes  \cite{hegde2020reproducibility} impacting transferability and post-processing scenarios across models.
Further, fine-tuning is subject to being data-scarce and
sensitive to noise \cite{feng2025universal}.
Thus, benchmarked experimental datasets are crucial in-addition to massive pre-training. 

Pre-trained atomistic foundational models, specifically those furnished with
TL enable greater parameterization efficiency.
Atomic cluster expansion (ACE) architecture-based models such as message passing atomic cluster expansion (MACE) and graph atomic cluster expansion (GRACE) exhibit equivariance and account for body-order correlations\cite{banchode2026machine}.
MACE-MP-0 model equipped through symmetric
tensor product operation, is now seen as a
reliable starting point for accelerated atomic-scale modeling\cite{batatia2025foundation}.  
Similarly, GRACE incorporates physically transparent graph
basis functions to efficiently capture semi-local and long-range
interaction energies and forces
\cite{lysogorskiy2026graph, bochkarev2024graph}. 

TL adapts, by virtue of foundational techniques, large pre-trained models to specific tasks.
The $matminer$\cite{ward2018matminer} library, a source of a variety of materials datasets, was made compatible with the transfer-learning framework, \modn model developed for the current work. 
The dense feed-forward deep neural network (DNN) was trained in an unsupervised manner using an autoencoder.
Here we built our pre-trained model with the MP dataset. 
We address challenges such as limiting the selection of required properties from label diversity in multiple datasets, class imbalance in experimental labels, and assessing the benefit of hybrid feature sets.
Alternative models, like, Random Forest (RF) and XGBoost (XGB) were used to compare with the current \modn model.
By integrating transfer learning with an optimized neural architecture, the developed pipeline offers robust and scalable predictions of materials properties.
Moving to the next primary goal of the current study, we narrowed our candidate search to (U)WBG ternary materials that satisfy both mechanical hardness and softness and exhibit favorable formation energies ($\le$ 0.2~eV/atom).
The proposed model's filtering scheme identified several potential ternary candidate systems, including B-C-N, Mg-Si-N, K-Mg/Zn/Te-F, and K-Ca-Cl/Br, with satisfactory prediction accuracy.
Further, crystal structures of these materials were optimized with DFT, and phonon calculations were performed to ensure minimum-energy structures. 
Furthermore, we explore MACE foundation models to assess their potential for computationally efficient materials screening by benchmarking their predictions against first-principles DFT results.
Predicted mechanical properties of (U)WBG materials were then classified
with ductility and brittleness measures.
Finally, we assess thermodynamic stability on the convex hull, together with dynamical stability, to analyze whether these compounds undergo irreversible decomposition.
These results highlight the strength of the fine-tuning approach in transfer learning to identify potential candidates  from hard-to-soft (U)WBG materials for future applications in optoelectronics, thermo-dosimeters, sensors for pollutant detection and radioluminescent devices, medical devices, etc.

 \section{Methods}{\label{sec:method}}

 \subsection{Model Development}
\begin{figure*}
    \includegraphics[width=0.95\linewidth,angle=0]{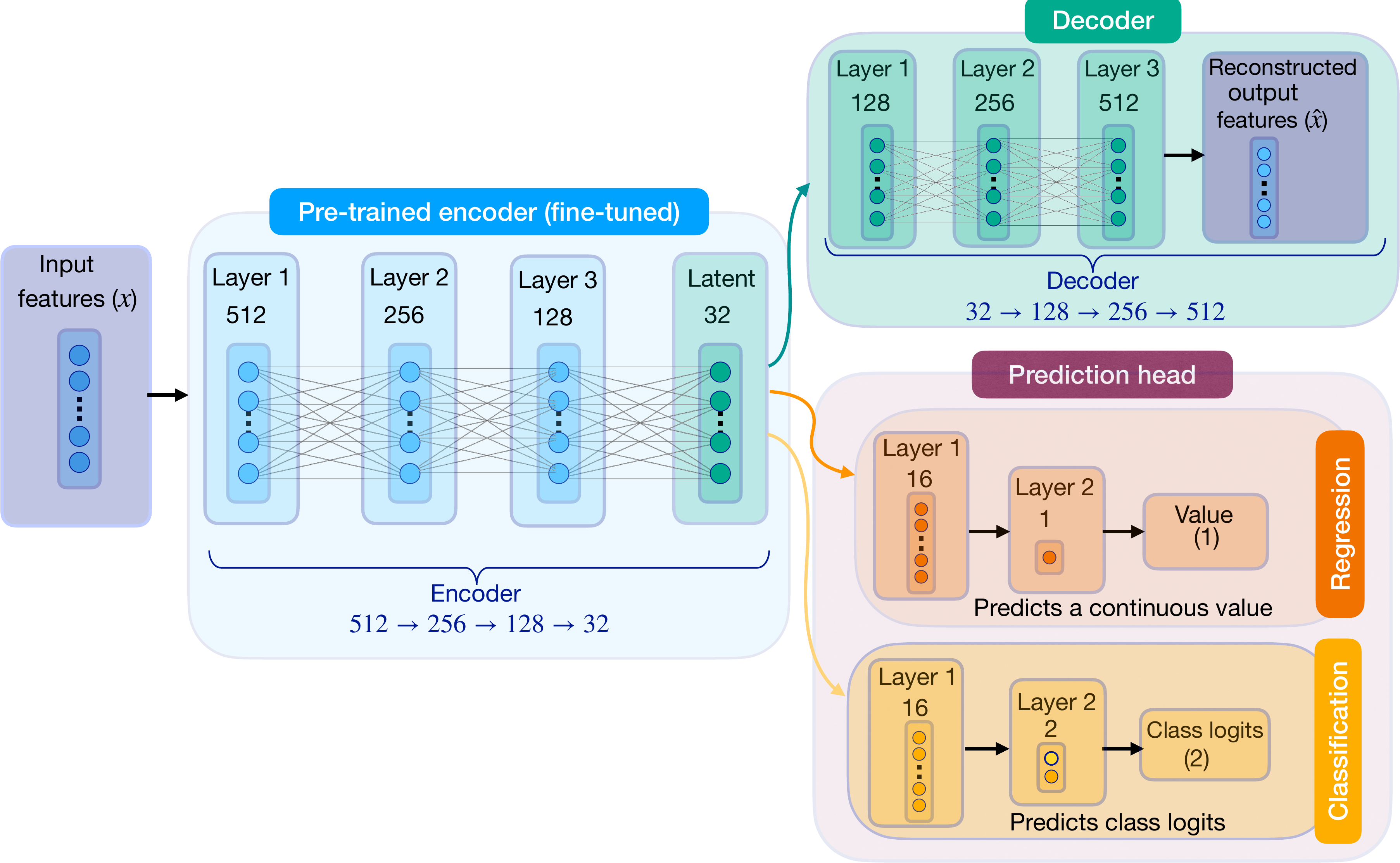}
\caption{\label{fig:workflow}
    Transfer learning framework based on a pre-trained autoencoder
    with a fine-tuned encoder. The shared encoder maps the 512-dimensional input
    to a 32-dimensional latent representation, which is used by the decoder
    for input reconstruction and by task-specific heads for binary
    classification or regression. The reconstruction and regression objectives
    use mean squared error (MSE), and mean absolute error (MAE), respectively,
    while binary classification uses cross-entropy loss.
}
\end{figure*}
\textit{Architecture:}
The model development phase centered on building and optimizing ML models for classification and regression tasks, with a primary focus on a transfer learning approach using a feed-forward deep neural network to be compatible with $matminer$ library---\modn.
Our architecture (see Figure \ref{fig:workflow}) was built on a standard autoencoder framework, where an encoder with four fully connected dense layers (512, 256, and 128 neurons) reduces the input into a 32-dimensional latent space before an independent decoder reconstructs it. 
Simultaneously, the shared encoder was specialized for a domain-specific task by feeding its learned feature representations into a dedicated prediction (regression and classification) head for subsequent predictions.
By using ReLU activation functions, layer normalization, and dropout regularization (0.1 in consecutive layers) the current model enhances training stability and prevents overfitting.

During fine-tuning, the Adam optimizer with differential learning rates was used by assigning a lower rate to the pre-trained encoder than to the prediction head, along with a ReduceLROnPlateau scheduler.
Early stopping halted training before the 50-epoch ceiling once validation performance stabilized.
Various datasets sized much smaller than the MP dataset (see Table \ref{tab:dataset}) were part of the fine-tuning benchmark.
An 80/20 train/test split of the dataset was used.

The \modn framework can operate on structural features beyond conventional Magpie compositional descriptors, allowing the shared encoder to learn structure-aware latent representations.
Crystal structure descriptors were extracted via $matminer$ directly from $Pymatgen~Structure~objects$\cite{ong2013python}, for example, radial distribution function (RDF) and FingerPrint (FP).
Smooth Overlap of Atomic Positions (SOAP) \cite{bartok2013representing,de2016comparing} was extracted from the DScribe\cite{himanen2020dscribe} library. 

\subsection{Datasets}
All datasets used in this study were taken from $matminer$'s library of datasets, except AFLOW, which was scraped using the online API\cite{aflowaflux,rose2017aflux}, and the dataset was further restricted to those samples that contain all four properties: formation energy, band gap, bulk modulus, and shear modulus, resulting in a final subset of 859 samples. 
Table \ref{tab:dataset} provides additional information on the number of samples and labels used in this study.

  \begin{table*}
  \caption{\label{tab:dataset}
      Information of datasets used in this study: Name, number of materials,
      feature types (compositional and structural),
      labels and ML specific task.
      Comp and Struc refer to compositional and structural features, respectively.
      Reg and Cla refer to ``Regression'' and ``Classification'' tasks, respectively.
  }
  \begin{ruledtabular}
  \begin{tabular}{llllll}
      Sl. no. & Name of datasets           & No. of                             & Features used & Labels used  & Task \\
              &                            & materials                          &               &              &      \\
  \hline
   1 & \mpdata\cite{jain2013commentary}   & 83989  & -           & -                & Unsupervised \\
   2 & \dieldata\cite{petousis2017high}   & 1056   & Comp, Struc & band$\_$gap      & Reg, Cla \\
   3 & \eformdata\cite{kim2017experimental}  & 1276   & Comp        & e$\_$form expt   & Reg                 \\
     &             &        &             & e$\_$form mp     & Reg \\
     &             &        &             & e$\_$form oqmd   & Reg \\
   4 & \eformkings\cite{wang2021framework}& 2135   & Comp        & expt$\_$form$\_$e& Reg \\
   5 & \superhard\cite{mansouri2018machine}  & 2540   & Comp, Struc & bulk$\_$modulus  & Reg \\
     &             &        &             & shear$\_$modulus &            \\
   6 & \egapkings\cite{kingsbury2022performance}  & 4604   & Comp        & expt$\_$gap      & Reg, Cla \\
   7 & \metaldata\cite{zhuo2018predicting}& 4921   & Comp        & is$\_$metal      & Cla             \\
   8 & \castelli\cite{castelli2012new}    & 18928  & Comp, Struc & e$\_$form        & Reg, Cla \\
     &             &        &             & gap gllbsc       &            \\
   9 & \jarvis\cite{choudhary2020joint}     & 25923  & Comp, Struc & e$\_$form        & Reg \\
     &             &        &             & gap opt          &            \\
     &             &        &             & bulk$\_$modulus  &            \\
     &             &        &             & shear$\_$modulus &            \\
  10 & \aflow\cite{rose2017aflux}         & 859    & Comp, Struc & enthalpy$\_$formation$\_$atom  & Reg \\
     &             &        &             & ael$\_$bulk$\_$modulus$\_$vrh  &            \\
     &             &        &             & ael$\_$shear$\_$modulus$\_$vrh &            \\
  \end{tabular}
  \end{ruledtabular}
  \end{table*}

\textit{Preprocessing:}
The preprocessing phase was critical in preparing the datasets for effective ML 
model training. 
Material formulae from
datasets were converted into $Pymatgen~Composition~objects$\cite{ong2013python} to enable consistent chemical composition analysis. 
Using $matminer$'s ElementProperty featurizer with the Magpie preset, 132
composition-based features were extracted, capturing statistical properties such as
\texttt{mean}, \texttt{mode}, \texttt{avg$\_$dev}, \texttt{range}, \texttt{minimum},
and \texttt{maximum} of elemental attributes
{\it e.g.},
\texttt{electronegativity},
\texttt{atomic radius},
\texttt{MeltingT},
\texttt{atomic number}, etc.
for each material's composition.
To ensure data quality, infinite values were replaced with NaNs, and all rows containing missing entries were subsequently removed.
We made a hybrid feature set by complementing compositional features with structural features, such as RDF, FingerPrint, and SOAP.
All features were standardized using StandardScaler to normalize their distributions, ensuring compatibility with gradient-based optimization in the DNN and improving convergence during training.
This preprocessing pipeline was designed to create a robust, consistent feature set
facilitating seamless TL.

\subsection{DFT Calculations}\label{method:dft}
The ternary materials were subjected to DFT calculations to construct phonon dispersion spectra. 
The details of the 7 ternary systems spread across 14 chemical compositions are summarized in Table \ref{tab:ternary_properties}
and discussed later in Section \ref{sec:resdis}C.

Crystal structures were obtained from the Materials Project Database \cite{jain2013commentary, horton2025accelerated} and $matminer$ JARVIS dataset\cite{choudhary2020joint} (see Supporting Information, Table S1).
For consistency, these crystal structures were relaxed with DFT calculations using the Perdew-Burke-Ernzerhof (PBE) generalized gradient approximation \cite{perdew1996generalized}. 
DFT calculations were performed using the Quantum ESPRESSO package\cite{giannozzi2009quantum}, while the inputs were prepared using the Atomic Simulation Environment (ASE) \cite{hjorth2017atomic}.
Core and valence electron interactions were modeled using projector-augmented wave (PAW) potentials with Kresse-Joubert optimization\cite{kresse1999ultrasoft}.
For crystal structure relaxation, a dense $7\times4\times3$ Monkhorst--Pack k-point mesh provided sufficient k-point density. 
The plane-wave kinetic energy cutoff was fixed at 60 Ry (816.34 eV) and the charge density cutoff was set to 480 Ry.  
Pulay stress corrections and Hellmann–Feynman forces were accounted for during structural optimization.
A strict threshold between successive energy convergence iterations was set to $10^{-8}$ Ry, with a charge-density mixing beta parameter of 0.4, while atomic forces were converged to  $10^{-4}$ Ry/Bohr.
Ion dynamics and minimization employed the Broyden-Fletcher-Goldfarb-Shanno (BFGS) optimization algorithm. 
Following this, phonon properties were calculated using the Phonopy package \cite{togo2015first} using the optimized crystal structure.
The finite displacement method (FDM) was utilized to calculate force constants for a $2\times2\times2$ supercell.
Atomic displacements were performed with a magnitude of 0.01 \AA~ to compute atomic forces via SCF calculations for each displacement.
The Brillouin zone of the supercells was sampled using a reduced k-point mesh of $4\times2\times2$.
Phonon band structures were plotted along the high-symmetry paths in the Brillouin zone. 

We also applied 
MACE potentials (MACE-MP and MACE-0b3) to optimize atomic positions and 
lattice parameters for the predicted systems. 
Further, lattice dynamical calculations were
carried out on optimized geometries and 
vibrational frequencies were 
computed using symmetrized force constants on $2\times2\times2$ supercell
to finally generate normalized phonon band spectra at a
fraction of the computational cost. 

\section{Results and discussion}{\label{sec:resdis}}
The performance of the present model, \modn was systematically evaluated using compositional and structural features employing four properties across eight different datasets from $matminer$ and AFLOW libraries for both regression and classification predictions.
Additionally, baseline comparisons were made using Random Forest (RF) and XGBoost (XGB) regressors/classifiers.
Following successful evaluation, we extended the \modn framework to search for ternary materials that satisfy both mechanical hardness and softness while also possessing electronic properties such as a wide band gap and a formation energy of $\le$ 0.2~eV/atom. 
To verify the prediction accuracy of \modn, we validated the top candidate materials via DFT calculations. 
Furthermore, to assess the potential of foundation models for accurate and computationally efficient materials characterization, we benchmarked predictions from the MACE-MP-0 and MACE-MP-0b3 variants of the MACE foundation model\cite{batatia2025foundation} against first-principles DFT results, with particular emphasis on phonon dispersion and dynamical stability.

\subsection{Regression Model Performance}
We evaluated the predictive performance of the \modn model using thermodynamic, electronic, and mechanical properties across both regression and classification tasks.
For regression-based assessment, we employed compositional and structural features--first using compositional features alone, and subsequently in a hybrid set that combined both.

The \modn model's regression predictions were evaluated using performance metrics, such as mean absolute error (MAE), coefficient of determination R$^2$, and Pearson correlation coefficient.
A thorough comparison is made with two standard tree-based models, RF and XGB. 
Table \ref{tbl:perf_reg} shows MAEs and standard deviations from 5-fold cross-validation for various properties from diverse datasets.

ML model accuracy and utility are generally driven by the choice of features and the quality of the training dataset.
Formation energies across various datasets range from $\approx$ --5.0 to +5.0 eV/atom (see Supporting Information, Figures S1--S5 for data distribution).
\eformdata and \eformkings have lower MAE values, which are quite comparable among the various models.
AFLOW has the fewest samples, and consequently the test set received as few as 85 samples. 
Therefore, performance drops across all models, with higher standard deviations.
Notably, the \castelli dataset showed improved performance with the hybrid feature set.
MAEs were reduced by nearly half compared to those obtained with the lone compositional features.
R$^2$ values improved from 0.42 to 0.87, indicating that the model captures a reasonable proportion of the variance in the data.
R$^2$ and Pearson correlation metrics are provided in the Supporting Information, Figures S6--S12.

Progression in materials property prediction has moved from hand-crafted structural fragment descriptors\cite{isayev2017universal}
and structure-free composition models like ElemNet\cite{jha2018elemnet} (0.050 eV/atom MAE) to architecture-optimized message-passing graph neural networks\cite{bechtel2025band}, which capture local atomic connectivity to reduce formation-energy prediction errors to 0.015 eV/atom.
Unlike earlier models (\citeauthor{isayev2017universal}, $\sim$26674 AFLOW samples;
\citeauthor{jha2018elemnet}, $\sim$275,759 OQMD samples) and recent GNNs (\citeauthor{bechtel2025band}, $\sim$62102 AFLOW samples) that depend on tens of thousands of DFT training entries, our transfer learning model generalizes effectively when sample sizes, material chemistry, and data fidelity change.
Specifically, our \modn model maintains MAE of $\sim$0.07--0.4 eV/atom (Table~\ref{tbl:perf_reg}) for formation-energy predictions across diverse unseen regimes, proving data efficiency on a small curated AFLOW subset (only 859 samples),
chemical transferability on oxide- and oxynitride-rich \castelli, and resilience across the DFT-to-experiment fidelity gap on \eformdata, and the cleaned \eformkings benchmark.

In contrast, the true band gap values of the \castelli dataset were reasonably well predicted, with low MAEs, though with poor R$^2$ values regardless of whether compositional or hybrid feature sets were used.
In fact, band gap values in \castelli are highly zero-inflated ($\approx$ 99\% with zero band gap, indicating metallic materials).
\dieldata and \egapkings showed improved R$^2$ values compared to that of \castelli.
The hybrid feature set did not improve performance for either \castelli or \dieldata.

   To establish a direct baseline against a recent published literature,
   \cite{sathyaseelan2026predicting}
   we compared our band gap predictions on {\texttt{expt$\_$gap}} dataset,
   where our RF, XGBoost, and \modn models
   closely reproduced the reported benchmark
   MAEs (RF: 0.2836, ANN: 0.3321, and XGBoost: 0.3575).
   Our values are,
   RF: 0.354$\pm$0.012,
   XGB: 0.357$\pm$0.017, and
   \modn: 0.397$\pm$0.026.

Predicting band gap remains a persistent challenge--with even state-of-the-art GNNs\cite{bechtel2025band} exhibiting unexplained prediction anomalies on well-represented chemistries like oxides--highlighting the need for clearer applicability boundaries and structurally and compositionally balanced training sets.
Apparently, \castelli serves as an ideal benchmark for illustrating a fundamental ML principle: even with identical input features, model performance varies substantially across target labels (enthalpy of formation and band gap), due to differences in their underlying feature--label relationships.

The \modn model showed an increase of $\approx$ 1.0 GPa in MAEs with the incorporation of the hybrid feature in case of \superhard dataset.
Similar trends were observed for R$^2$ values.
Overall, for the AFLOW dataset, we noticed that performance drops for the target band gap, bulk modulus, and shear modulus compared to other datasets.
However, by removing the 10 worst outliers, R$^2$ values have improved up to 0.86--0.94 based on the property used for prediction (see Supporting Information, Figures S10--S12).

 %====================================================================
  \begin{table*}
  \caption{\label{tbl:perf_reg}
      Performance matrices
      of regression models (RF, XGB, and \modn) for various experimental
      and computed targets from different datasets retrieved
      from $matminer$ library employing compositional and structural features.
      Evaluation metric is MAE (lower the better $\downarrow$ ) 
      along with standard deviations 
      (given within parentheses)
      from the 5-fold cross-validation.
      Comp and Struc refer to compositional and structural features, respectively.
      }
  \begin{ruledtabular}
  \begin{tabular}{lccccccc}
           & \multicolumn{3}{c}{Comp}
           &
           & \multicolumn{3}{c}{Comp + Struc}\\
  \cline{2-4}\cline{6-8}
           & \multicolumn{7}{c}{Formation energy}\\
  \cline{2-4}\cline{6-8}
  Datasets & \multicolumn{1}{c}{RF} 
           & \multicolumn{1}{c}{XGB}
           & \multicolumn{1}{c}{\modn}
           & \multicolumn{1}{c}{}
           & \multicolumn{1}{c}{RF}
           & \multicolumn{1}{c}{XGB}
           & \multicolumn{1}{c}{\modn} \\
  \hline
  \eformdata & 0.070         & 0.067         & 0.074        \footnote{MP: 0.086 (0.012); OQMD: 0.089 (0.007)}
                                                             && -             & -             & -            \\
             &       (0.004) &       (0.001) &       (0.003)                                                 
                                                             && -             & -             & -            \\
  \eformkings& 0.119         & 0.111         & 0.117         && -             & -             & -            \\
             &       (0.005) &       (0.007) &       (0.006) && -             & -             & -            \\
  \castelli  & 0.581         & 0.518         & 0.422         && 0.230         & 0.193         & 0.185        \\
             &       (0.004) &       (0.004) &       (0.002) &&       (0.007) &       (0.005) &       (0.002)\\
  \aflow     & 0.190         & 0.184         & 0.194         && -             & -             & -            \\
             &       (0.013) &       (0.015) &       (0.023) && -             & -             & -            \\
  %%===========================================================================================================================================
  \hline                                                                                                                                     
           & \multicolumn{7}{c}{Band gap}\\                                                                                                  
  \hline                                                                                                                                     
  \castelli & 0.108         & 0.121         & 0.109         && 0.101         & 0.107         & 0.106        \\
            &       (0.010) &       (0.012) &       (0.008) &&       (0.005) &       (0.003) &       (0.010)\\
  \dieldata & 0.510         & 0.479         & 0.542         && 0.598         & 0.578         & 0.598        \\
            &       (0.024) &       (0.024) &       (0.032) &&       (0.032) &       (0.023) &       (0.069)\\
  \egapkings& 0.445         & 0.448         & 0.469         && -             & -             & -            \\
            &       (0.022) &       (0.019) &       (0.017) && -             & -             & -            \\
  \aflow    & 0.622         & 0.634         & 0.644         && -             & -             & -            \\
            &       (0.043) &       (0.040) &       (0.068) && -             & -             & -            \\
  %%===========================================================================================================================================
  \hline                                                                                                                                     
           & \multicolumn{7}{c}{Bulk modulus}\\                                                                                              
  \hline                                                                                                                                     
  \superhard &13.709         &13.361         &14.491         &&14.336         &13.496         &13.684        \\
             &       (0.493) &       (0.710) &       (0.931) &&       (0.586) &       (0.333) &       (0.276)\\
  \aflow     &20.300         &19.766         &22.344         && -             & -             & -            \\
             &       (2.872) &       (3.372) &       (3.537) && -             & -             & -            \\
  %%===========================================================================================================================================
  \hline                                                                                                                                     
           & \multicolumn{7}{c}{Shear modulus}\\                                                                                             
  \hline                                                                                                                                     
  \superhard &11.756         &11.630         &12.674         &&11.972         &11.698         &11.628        \\
             &       (0.609) &       (0.501) &       (0.715) &&       (0.438) &       (0.417) &       (0.628)\\
  \aflow     &17.521         &16.744         &18.173         && -             & -             & -            \\
             &       (2.323) &       (2.300) &       (1.961) && -             & -             & -            \\
  %%===========================================================================================================================================
  \end{tabular}
  \end{ruledtabular}
  \end{table*}
 %====================================================================
\subsection{Classification Model Performance}
Throughout this section, the current model \modn can be read as ``TL''.
The TL model's classification predictions were evaluated using performance metrics such as the receiver operating characteristic area under the curve (ROC-AUC) and binary performance metrics such as F-score.
Standard deviations are reported from 5-fold cross-validation for TL, RF, and XGB models.
  \begin{figure*}
    \includegraphics[width=0.99\linewidth,angle=0]{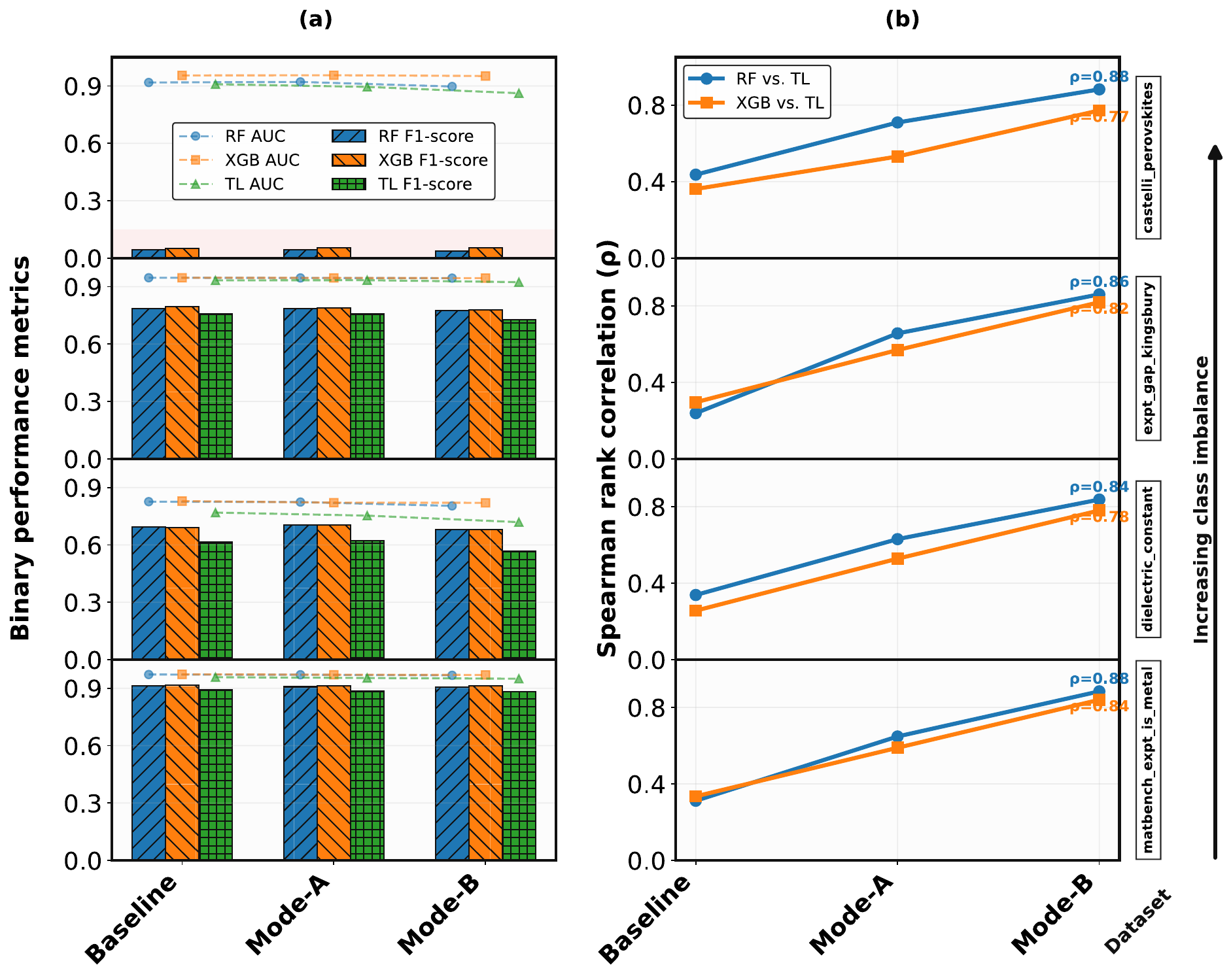}
  \caption{\label{fig:feat_rank}
        (a) Binary classification metric F1-score along with AUC and
        (b) Spearman rank correlations ($\rho$)
        from class-balanced to high class-imbalanced materials dataset. 
        The negative-to-positive class proportions vary ranging 
        from 50:50 (balanced), 58:42 (mild skew), 76:24 (low skew)
        up to 98:2 (high skew), respectively, indicated by ``
        Increasing class imbalance arrow''.
        Mode-A and mode-B models used features with zero-masking (for a few),
        and baseline model had all compositional features included during training.
        TL in figure legend refers to current model \modn.
      }
  \end{figure*}
For classification tasks, multiple datasets exhibiting a broad spectrum of target class distributions were chosen, for example,
  \metaldata,
  \dieldata,
  \egapkings,
  \castelli
  \cite{petousis2017high,kingsbury2022performance,zhuo2018predicting}
for metallicity and wide band gap as targets.
These four datasets span from a perfectly balanced (50:50 ratio), through mild to lower distributions (e.g., 58:42 and 76:42), reaching up to highly imbalanced scenarios (e.g., 98:2) where the positive class represents a rare event.
Therefore, to evaluate the performance of our TL model, instead of relying solely on classification metrics, we used feature ranking and compared it with tree-based models, such as RF and XGB.

Considering only compositional features, we set up a three-mode ablation study as,
(i) baseline, (ii) mode-A, and (iii) mode-B using a feature masking strategy.
Mode-A and mode-B models used zero-masking for certain features, whereas the baseline had no zero-masked features.
To design our three-mode pipeline, we calculated a disagreement score based on the variance of each feature's rank across different models.
Features with high disagreement scores were then used to define our experimental modes.
Mode-A models were zero-masked
  for features
  \texttt{GSvolume$\_$pa},
  \texttt{Column},
  \texttt{MeltingT}, and
  \texttt{MendeleevNumber}
  whereas mode-B had the
  \texttt{Valence}, and
  \texttt{Unfilled}
  features zero-masked
  for all statistical permutations (\texttt{mean}, \texttt{mode}, \texttt{avg$\_$dev}).
  
As illustrated in Figure~\ref{fig:feat_rank}(a) all evaluated architectures achieve high AUC values along with their aggregate standard deviations (from 5-fold cross validation) across datasets:
  %Area Under the Receiver Operating Characteristic curve
  (i) baselines:
  $AUC_{XGB} = 0.926 \pm 0.057$,
  $AUC_{RF} = 0.916 \pm 0.055$, and
  $AUC_{TL} = 0.892 \pm 0.073$;
  (ii) mode-A:
  $AUC_{XGB} = 0.923 \pm 0.060$
  $AUC_{RF} = 0.915 \pm 0.056$, and
  $AUC_{TL} = 0.884 \pm 0.079$;
  (ii) mode-B:
  $AUC_{XGB} = 0.922 \pm 0.059$
  $AUC_{RF} = 0.903 \pm 0.063$, and
  $AUC_{TL} = 0.864 \pm 0.089$.
This indicates that the learned representation contains a robust signal capable of cleanly separating positive class from the negative class.
Above all, for the extremely class-imbalanced dataset, AUC scores were as high as $\approx$0.9.
Despite this strong latent discrimination power, the corresponding binary $F_1$-scores collapse uniformly to a highly restricted noise floor ($F_1 \le  0.05$) shown by a shaded region in Figure~\ref{fig:feat_rank}(a), top.

Evaluating model performance through classification metrics yielded an erroneous diagnosis of training failure for predicting rare classes due to the default boundary threshold, here, 0.5 for binary classification.
To decouple this thresholding bottleneck from validation, we computed Spearman rank correlations ($\rho$).
Unlike binary class counts, the ranking scheme shows a structured convergence under systematic feature masking via mode-A and mode-B.
In their native baseline state, the TL deep neural network and the tree classifiers show low architectural resemblance ($\rho_{RF/XGB \text{ vs. } TL} \approx 0.3$) for feature$\leftrightarrow$label mapping.
However, ranking profiles shortly aligned toward the TL baseline ($\rho_{RF/XGB \text{ vs. } TL} \approx 0.5$) in mode-A, followed by mode-B with a surge up to $\rho_{RF/XGB \text{ vs. } TL} \approx 0. 8$ (Figure~\ref{fig:feat_rank}(b)).

While different ML  architectures utilize entirely different feature-ranking strategies in their baselines, the Magpie materials descriptor space possesses a high degree of structural redundancy. 
Systematically zero-masking feature blocks via Mode-A and Mode-B fail to degrade binary classification performance for any architecture ($\Delta$ F1-score \(\le 0.02\)), see Figure~\ref{fig:feat_rank}(a).
Instead, diverse model architectures seem to converge to certain alternate pathways, via remaining, highly redundant physical descriptors
  (\texttt{Electronegativity},
  \texttt{CovalentRadius}, and
  \texttt{Row})
  to isolate the target properties
  with the increase of feature ranking correlations.
This demonstrates that tabular materials models are highly resilient to feature omission due to dense multicollinearity in atomic property descriptors.

 %====================================================================
  \begin{table}
  \caption{\label{tbl:perf_cla}
      Performance matrices
      of classification models (RF, XGB, and \modn) for predicting WBG as positive class 
      from two datasets retrieved from $matminer$ library
      employing compositional and structural features.
      Evaluation metric is AUC (higher the better $\uparrow$) 
      along with standard deviations 
      (given within parentheses)
      from the 5-fold cross-validation run.
      Comp and Struc refer to compositional and structural features, respectively.
      Materials with
      $\{1.2 \le E_g \le 3\}$ 
      are classified as positive class, {\it i.e.}, WBG class.
      }
  \begin{ruledtabular}
  \begin{tabular}{lcc}
           & \multicolumn{1}{c}{Comp} & \multicolumn{1}{c}{Comp + Struc}\\
  \cline{2-3}
  Models   & \multicolumn{2}{c}{castelli$\_$perovskites, WBG}\\
  \hline
   RF   & 0.918 (0.009) & 0.901 (0.013) \\
   XGB  & 0.955 (0.010) & 0.956 (0.010) \\
   \modn& 0.909 (0.017) & 0.916 (0.011) \\
  \hline
           & \multicolumn{2}{c}{dielectric$\_$constant, WBG}\\
  \hline
   RF   & 0.826 (0.031) & 0.785 (0.040) \\
   XGB  & 0.829 (0.040) & 0.775 (0.031) \\
   \modn& 0.769 (0.030) & 0.755 (0.039) \\
  \end{tabular}
  \end{ruledtabular}
  \end{table}
 %%====================================================================
 %====================================================================

Classification model performance (see Table \ref{tbl:perf_cla}) remained relatively consistent across both \dieldata and \castelli datasets after incorporating the hybrid feature set, with a difference in AUC of approximately 0.1 ($\Delta$AUC $\approx$ 0.1).

To the best of our knowledge, WBG classification using ML models has not been reported so far in the literature. 
However, metals/non-metals classification reports exist.
The \modn achieves an AUC of 0.96, remaining competitive with the 0.93 and 0.99 reported by \citeauthor{isayev2017universal} and \citeauthor{bechtel2025band}, respectively, despite operating without massive, task-specific training sets.

Overall, these regression and classification results demonstrate the robustness of our \modn framework for generalizable materials discovery without relying on massive, domain-specific training sets.

 %%====================================================================
 %%====================================================================
  \subsection{Ternary Materials: Hard-to-Soft with WBG}
  \begin{figure*}
    \includegraphics[width=0.99\linewidth,angle=0]{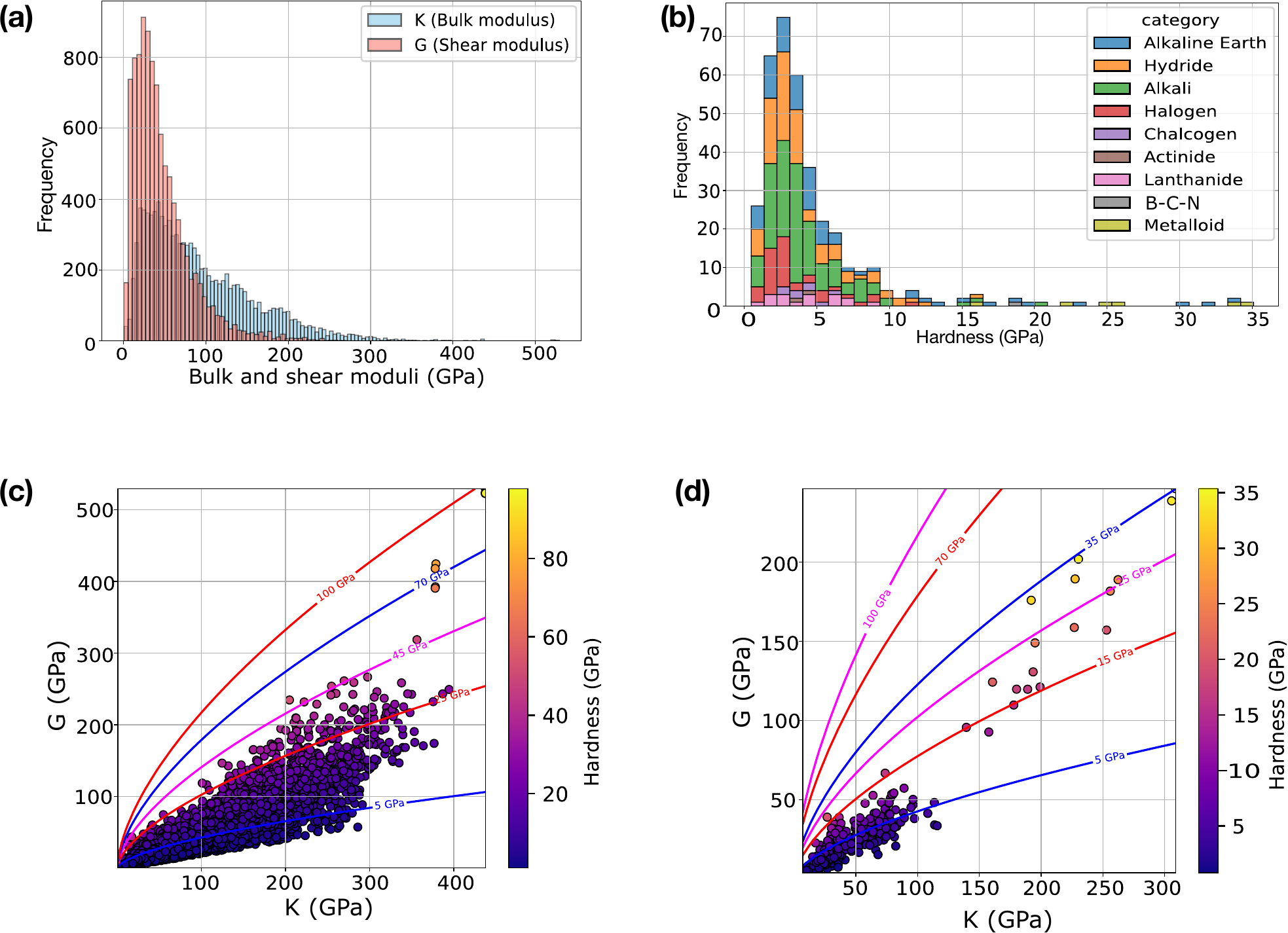}
  \caption{\label{fig:hardness_wbg_contour}
        Distributions of
        (a) bulk (K) and shear (G) moduli,
        (b) materials hardness category,
            for 10005 samples and 364 ternary samples, respectively;
        (c) and (d) hardness contours
            for 10005 samples and 364 ternary samples, respectively.
            Color-bar intensity shows the Vickers hardness (H)
            calculated by Tian’s\cite{tian2012microscopic} 
            empirical model ($H=0.92 k_{P}^{1.37} G^{0.708}$) using
            Pugh's ratio $k_{P}=G/K$.
            The solid curves highlight the hardness contours of choice. 
      }
  \end{figure*}
The \jarvis dataset listed in the $matminer$ library, originally taken from the JARVIS DFT database, contains bulk material properties computed using OptB88vdW and TBmBJ functionals \cite{choudhary2018elastic}.
In this section, our \modn model's regression predictions are done for properties:
bulk modulus (K), shear modulus (G), hardness (H), formation energy ($E_f$) and band gap ($E_g$).
Our multi-stage filtering strategy narrowed the initial 25923 candidates to 10005 entries satisfying
$E_f \le 0.2$ eV/atom~,
   $0.2 \le \frac{G}{K} \le 4.0$~,
   $0 \le G \le 550$ GPa~, and
   $0 \le K \le 550$ GPa~;
   and subsequently reduced by further
   eliminating oxides to 364 candidates
   as (U)WBG ternary materials with $E_g > 3.0$ eV.
   Notably, $\mathrm{BC_2N}$ and $\mathrm{B_2C_4N_2}$
   belongs to the well-established class of historical
   WBG materials (see Figure \ref{fig:wbginto}),
   which will be discussed in detail later. 

The dataset includes materials ranging from superhard to flexible mechanical properties, including B-C-N, Al-Ga-N, W-C-Re, and Bi-Sb-S.
The distribution of bulk and shear modulus of these samples is depicted in Figure \ref{fig:hardness_wbg_contour}(a);
the scatter plot (Figure \ref{fig:hardness_wbg_contour}(c)) portrays distribution of
samples across ~5, 25, 70, and 100 GPa hardness contours for 10005 samples.
The final 364 (U)WBG ternary materials are categorized into different groups including alkaline earth metal, hydride, alkali metal, halogen, chalcogen,
actinide, lanthanide, B-C-N, and metalloid (Figure \ref{fig:hardness_wbg_contour}(b)) to aid in future design and selection
of ternary compounds; 
the hardness contour is shown in Figure \ref{fig:hardness_wbg_contour}(d).

\begin{figure*}
    \includegraphics[width=0.95\linewidth,angle=0]{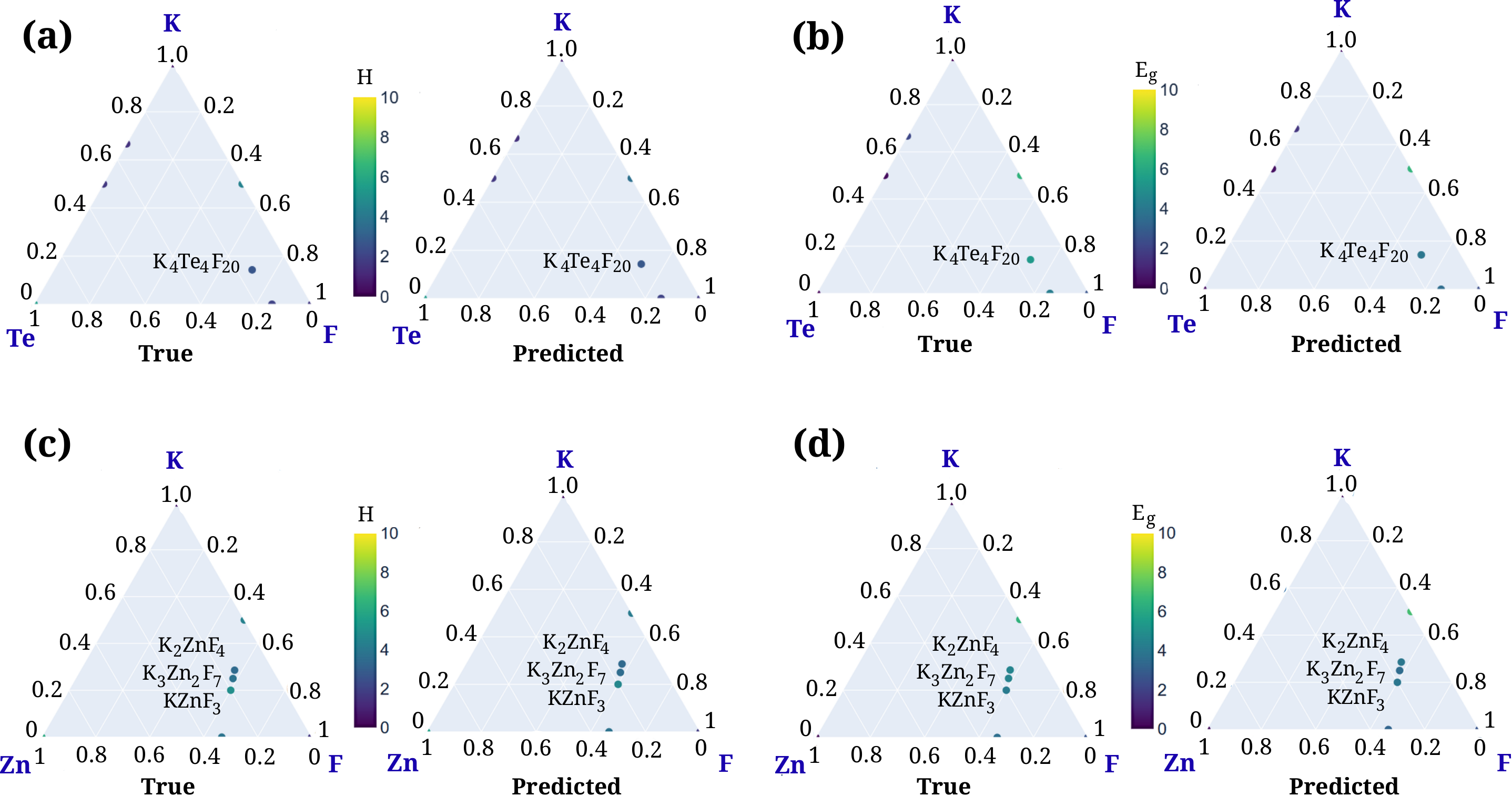}
\caption{\label{fig:main_ternary}
    Triangular graphs depicting model performance. True (T) vs predicted (P)
    values for hardness (H/GPa) and band gap ($E_g$/eV) are plotted:
    (a) T vs P hardness for $\mathrm{K_4Te_4F_{20}}$,
    (b) T vs P band gap for $\mathrm{K_4Te_4F_{20}}$,
    (c) T vs P hardness for K-Zn-F compositions
    ($\mathrm{K_2ZnF_4}$,
     $\mathrm{K_3Zn_2F_7}$
     and $\mathrm{KZnF_3}$); and
    (d) T vs P band gap for K-Zn-F compositions.
}
\end{figure*}

Equilateral triangular plots are robust tools for representing three-way distributions of elemental compositions and for predicting mechanical and structural properties. 
The corners of the triangle represents 100\% composition of a single element. 
The points on the edges signify binary elemental distribution, and any point within
the enclosed space denotes ternary composition of the material. 
We focused on alkali, alkaline earth, and halides to capture superhard to flexible materials, specifically tuning for wide band gaps ($> 3.0$ eV). 
The exercise was performed on systems selected for their variability in hardness. 
This test is supported by earlier reports on superhard materials \cite{chen2021machine}. 

The materials are chosen to capture systems existing in different hardness ranges: $>40$ GPa (B-C-N), 
$30-40$ GPa (Mg-Si-N), 
$5-10$ GPa (K-Mg-F),
$3-5$ GPa (K-Te-F and K-Zn-F) and lastly 
$< 3$ GPa (K-Ca-Cl and K-Ca-Br).
Ternary graphs are plotted for true and predicted values for hardness (H),
band gap ($E_g$), bulk modulus (K) and shear modulus (G) (see Figures \ref{fig:main_ternary}(a-d)).
Table \ref{tab:ternary_properties} summarizes
the chemical composition, true vs predicted mechanical and electronic properties
of the resulting materials. We also classify the materials as ductile/brittle
by computing Pugh's ratio\cite{seddik2012elastic}
using predicted values given in Table \ref{tab:ternary_properties}.
The parameter facilitates quick screening of materials for engineering.
Cubic boron nitride (c-BCN) single crystal exhibits Vickers
hardness between 40 - 55 GPa \cite{sarin2014comprehensive}.
Various BCN compositions form a range of orthorhombic high thermal
conductivity materials exhibiting versatile optoelectronic \cite{lim2017band},
phonon and optical properties. The materials possess characteristic
low dielectric constant and high elastic modulus. Amongst these,
materials showcasing 1:1 B:N ratio result in superhard materials
possessing hardness > 40 GPa \cite{chen2021machine}. Our model predicted
73.57 GPa hardness for $\mathrm{BC_2N}$ material, comparable to true
value 73.98 GPa and experimental value of 76 GPa \cite{solozhenko2001mechanical}
(Supporting Information, Figure S13(a)).
The band gap ($E_g$) for $\mathrm{B_2C_4N_2}$ predicted by our model (2.40 eV)
showcases great acceptance to true value (2.46 eV).
Similar observation was made for $\mathrm{BC_2N}$ composition potraying a
predicted value of 2.20 eV against a true value of 2.05 eV 
(Supporting Information, Figures S13(a-b)).

%%====================================================================
%%====================================================================

\begin{table*}[t]
  \centering
  \small 
  \setlength{\tabcolsep}{0pt}
  
  \caption{True vs predicted (pred) electronic and mechanical properties of the ternary material systems.
  }
  \label{tab:ternary_properties}
  
  \renewcommand{\arraystretch}{1.2}
  
  \begin{tabular*}{\textwidth}{@{\extracolsep{\fill}} l l *{8}{c} c c @{}}
  \toprule
  
  \textbf{Ternary material} & 
  \multirow{2}{*}{\textbf{Composition}} & 
  \multicolumn{2}{c}{\textbf{Hardness}} &
  \multicolumn{2}{c}{\textbf{Band gap}} & 
  \multicolumn{2}{c}{\textbf{Bulk Modulus}} &
  \multicolumn{2}{c}{\textbf{Shear Modulus}} &
  \textbf{Pugh} & 
  \multirow{2}{*}{\textbf{Nature}} \\
  
  \textbf{system} & & \multicolumn{2}{c}{\textbf{(GPa)}} & \multicolumn{2}{c}{\textbf{(eV)}} & \multicolumn{2}{c}{\textbf{(GPa)}} & \multicolumn{2}{c}{\textbf{(GPa)}} & \textbf{Ratio} & \\
  
  \cmidrule(lr){3-4} \cmidrule(lr){5-6} \cmidrule(lr){7-8} \cmidrule(lr){9-10}
  
  & & \textbf{True} & \textbf{Pred} & \textbf{True} & \textbf{Pred} & \textbf{True} & \textbf{Pred} & \textbf{True} & \textbf{Pred} & & \\
  \midrule   
    \multirow[t]{2}{*}{\textbf{B-C-N}} 
  & $\mathrm{BC_2N}$ & 73.98 & 73.57 & 2.05 & 2.20 & 377.99 & 379.67 & 417.93 & 402.23 & 0.94 & Brittle\\
  & $\mathrm{B_2C_4N_2}$ & 75.95 & 71.34 & 2.46 & 2.40 & 378.82 & 377.08 & 424.49 & 418.78 & 0.90 & Brittle \\
  \hline
  
  \multirow[t]{3}{*}{\textbf{Mg-Si-N}} 
  & $\mathrm{MgSiN_2}$ & 33.92 & 34.05 & 4.43 & 4.43 & 230.18 & 230.66 & 201.75 & 185.64 & 1.24 & Brittle \\
  & $\mathrm{Mg_2Si_2N_4}$ & 17.13 & 16.49 & 3.70 & 3.70 & 180.07 & 175.66 & 119.76 & 113.69 & 1.54 & Brittle\\
  & $\mathrm{Mg_4Si_4N_8}$  & 14.80 & 13.98 & 4.46 & 4.36 & 177.79 & 168.92 & 109.77 & 98.77 & 1.71 & Brittle \\
  \hline
  
  \multirow[t]{2}{*}{\textbf{K-Mg-F}} 
  & $\mathrm{KMgF_3}$ & 9.22 & 9.37 & 7.68 & 7.00 & 78.00 & 79.98 & 51.12 & 47.70 & 1.67 & Brittle\\
  & $\mathrm{K_2MgF_4}$ & 5.27 & 4.77 & 6.96 & 6.01 & 55.69 & 56.21 & 30.67 & 26.03 & 2.15 & Ductile \\
  \hline
  
      \textbf{K-Te-F} & $\mathrm{K_4Te_4F_{20}}$ & 2.70 & 2.77 & 5.35 & 3.93 & 16.34 & 16.35 & 10.03 & 6.98 & 2.34 & Ductile \\
  \hline
  
  \multirow[t]{3}{*}{\textbf{K-Zn-F}} 
  & $\mathrm{K_2ZnF_4}$ & 3.44 & 3.41 & 4.54 & 3.96 & 52.64 & 46.94 & 23.53 & 23.42 & 2.00 & Ductile \\
  & $\mathrm{K_3Zn_2F_7}$ & 3.78 & 3.56 & 4.48 & 3.49 & 60.84 & 53.05 & 27.05 & 27.51 & 1.92 & Ductile \\
  & $\mathrm{KZnF_3}$   & 4.95 & 4.65 & 4.16 & 3.91 & 78.37 & 79.80 & 36.58 & 35.82 & 2.22 & Ductile \\
  \hline
  
  \multirow[t]{3}{*}{\textbf{K-Ca-Br}} 
  & $\mathrm{KCaBr_3}$ & 1.72 & 1.68 & 4.16 & 4.25 & 19.96 & 19.02 & 8.87 & 8.07 & 2.35 & Ductile \\
  & $\mathrm{K_2Ca_2Br_6}$  & 2.32 & 2.28 & 4.53 & 4.25 & 23.46 & 22.13 & 11.53 & 9.78 & 2.26 & Ductile \\
  \hline
  
  \multirow[t]{4}{*}{\textbf{K-Ca-Cl}} 
  & $\mathrm{KCaCl_3}$ & 2.54 & 2.50 & 4.97 & 4.45 & 24.31 & 23.93 & 12.39 & 11.07 & 2.16 & Ductile \\
  \bottomrule
  \end{tabular*}
\end{table*}

Our model predicted H of 34.05 GPa for $\mathrm{MgSiN_2}$ (Supporting Information, Figures S13(e-f), a wurtzite-structured ferroelectric exhibiting an orthorhombic crystal\cite{kageyama2025realization} structure that has been widely used in the ceramic industry and as a sintering additive \cite{lenvcevs2011decomposition} attributed to low contact surface area\cite{bruls2002preparation}. 
The material also exhibits photoluminescent behaviour\cite{kulshreshtha2009photoluminescent} and behaves as an excellent phonon conductor\cite{quirk2014band}. 
Further, it is associated with anisotropic thermal expansion exhibiting thermal conductivity of 28 W/mK\cite{raasander2017structure}, making it well-suited for short-wavelength, high-power electronics and piezoelectric applications. Our prediction is close to the true hardness value: 33.92 GPa. 
Further, we predicted other compositions showing appreciable hardness, which could be later explored as potential candidates for instrument fabrication. For instance, $\mathrm{Mg_2Si_2N_4}$ and $\mathrm{Mg_4Si_4N_8}$ are predicted to possess hardness of 16.49 GPa and 13.98 GPa, respectively. 
Our model showcased a perfect fit for prediction of $E_g$ for $\mathrm{MgSiN_2}$
and $\mathrm{Mg_2Si_2N_4}$, exhibiting values of 4.43 eV and 3.70 eV, respectively.

Ternary perovskite-like fluorides, owing to their wide band gaps, are well known for their use as vacuum-ultraviolet (VUV)-transparent lens materials in optical lithography steppers\cite{nishimatsu2002band}.
$\mathrm{KMgF_3}$ exhibits a cubic perovskite framework and shows potential as a transparent material for the UV-visible region. 
The material has been extensively used for fabrication of thermo-dosimeters, sensors for pollutant detection, and radioluminescent devices\cite{pilania2013first, sahli2016study, zhang2023corrosion}.
$\mathrm{KMgF_3}$ is also known for robust applications in medical devices.
Nanorods fabricated with this material are biocompatible and exhibit antibacterial action. Further, the anti-inflammatory properties aid wound repair and foster bone healing\cite{qu2026surfactant}. 
Our model predicted a hardness of 9.37 GPa, close to the true hardness of 9.22 GPa.
The WBG associated with the material is predicted to be 7.00 eV for $\mathrm{KMgF_3}$.
Further, the model also predicted another composition $\mathrm{K_2MgF_4}$
possessing an appreciable value on the hardness scale (4.77 GPa) and a band gap of 6.01 eV; see Supporting Information, Figures S13(c-d).

$\mathrm{K_4Te_4F_{20}}$
is a thermodynamically stable, non-magnetic distorted orthorhombic crystal.
Explored as a birefringent and luminescent material, it is associated with excellent solar-blind UV transparency and is used to device UV optical
crystals and robust photonic materials. 
Association of Mn$^{4+}$ with $\mathrm{K_4Te_4F_{20}}$ forms a stable red phosphor exhibiting photoluminescent properties for W-LED applicatons\cite{zhou2026electronegativity}.
The material lattice is composed of K$^{+}$ cations and distinct
TeF$_5^{-}$ anions which remain in the solid phase\cite{greenwood1966vibration}.
Structural anisotropy is manifested due to stereo chemically-active
lone pairs (SCALPs), associated with Te$^{IV}$ atom which forms
shorter Te-F bond with the axial atom compared to the basal
atoms\cite{chemban2026structural}. Such an arrangement adds on to
thermal stability and optical response of the material.
Our model predicted band gap of 3.93 eV and hardness of 2.77 GPa
given in Table \ref{tab:ternary_properties}.  

Our model predicted 3 major compositions  of K-Zn-F material
namely $\mathrm{K_2ZnF_4}$, $\mathrm{K_3Zn_2F_7}$ (space group $I4/mmm$)
and $\mathrm{KZnF_3}$ with space group ($Pm\bar{3}m$). 
The former 2 possess tetragonal crystal symmetry and the latter is a
cubic fluoroperovskite. The material is utilized as a lighting phosphor
and luminophore, finding applications as a tunable laser and single-source
precursor for fluoride-doped ZnO nanocrystals \cite{ahmad2011application}.
$\mathrm{K_2ZnF_4}$ doped with transition metal ions such as
Cr$^{3+}$ or V$^{2+}$ allows maneuvering of zero-field splitting parameters.
The sensitivity of transition metals to local crystal field splitting
enable tunability of solid-state lasers from visible to IR ranges.
The band gap and hardness predicted for
$\mathrm{K_2ZnF_4}$ and $\mathrm{K_3Zn_2F_7}$ are
3.96 eV, 3.41 GPa and 3.49 eV, 3.56 GPa, respectively. 
On the other hand, $\mathrm{KZnF_3}$ functions as a fluoroperovskite
upon doping with Eu, Yb and Li for dosimetry applications\cite{guckan2022tl}.
The fabrication of Eu introduces luminescent properties to expand use-cases
towards good thermal stability, light system and white system
emissions \cite{wang2013facile}. Further, the material operates as a
quick-response scintillator for efficient conversion of high-energy
ionizing radiations into visible light photons, fabricated as medical
imaging devices \cite{ayub2024impact}. Our model predicted hardness
of 4.65 GPa with $E_g$ of 3.91 eV for $\mathrm{KZnF_3}$ 
(Table \ref{tab:ternary_properties}).

As discussed, our model predicted three ternary systems having
K-M-F elemental constitution with M = Mg/Te/Zn.
The results reveal that while $\mathrm{KZnF_3}$ and $\mathrm{KMgF_3}$
systems form predominant cubic cystals with high-symmetry perovskite-like
framework, K-Te-F majorly forms distorted lower-symmetry orthorhombic $\mathrm{K_4Te_4F_{20}}$ material. 
This can be attributed to the fact that, unlike divalent Mg$^{2+}$ and Zn$^{+2}$ cations, Te exhibits higher oxidation states, contributing to steric crowding and lone-pair electronic distribution, leading to distortion of the crystal to lower symmetry. 
Interestingly, $\mathrm{K_4Te_4F_{20}}$ exhibits an intermediate band gap of
about 3.93 eV between 7.00 eV accounted for by $\mathrm{KMgF_3}$ and
3.91 eV exhibited by $\mathrm{KZnF_3}$.
On the other hand, $\mathrm{K_4Te_4F_{20}}$ is most flexible among the lot,
possessing a hardness of 2.77 GPa.
The $d-p$ orbital covalent interactions of $\mathrm{K_4Te_4F_{20}}$,
backed with ductility (see, Table \ref{tab:ternary_properties})
and thermodynamic stability (Table \ref{tab:material_classes})
can be further explored to fabricate flexible thermoelectric,
UV transparent materials
utilizing the crystal's anharmonicity\cite{shang2026exceptional}. 

Lastly, perovskites like $\mathrm{KCaBr_3}$ and $\mathrm{KCaCl_3}$ are
explored as indirect band gap materials\cite{pingak2024novel}.
$\mathrm{KCaBr_3}$ is utilized as a lead-free halide perovskite with
low reflectivity and high absorption. The material is harnessed in
integrated circuits, solar cells, microelectronics and green energy
alternative\cite{haq2021ultra}. The two compositions of K-Ca-Br system
found were $\mathrm{KCaBr_3}$ and $\mathrm{K_3Ca_3Br_6}$,
predicted to possess hardness of 1.68 GPa and 2.28 GPa.
Both compositions exhibit $E_g$ of 4.25 eV 
(see Supporting Information, Figures S14(a-b). 
$\mathrm{KCaCl_3}$ is a wide-band gap, low
reflectivity and highly transparent material adopted in conductive coatings
and preparation of micro-electronic components to route UV and visible
light frequencies. The chloroperovskite is utilized to build smart
cooling layers on infrastructure exteriors\cite{zia2022ab}.
It functions a powerful catalyst in host matrices like CaO and KCl.
Further, the material is utilized in biodisel production to enhance
the yield of Fatty Acid Methyl Esters (FAME) during transification of
plant oils\cite{jin2018effect}. Our model predicted hardness of
2.50 GPa against true value of 2.54 GPa and
predicted band gap of 4.45 eV against 4.97 eV true value
(see Supporting Information, Figures S14(c-d)).

 \subsection{Dynamical Stability Analysis using Phonon Dispersion Spectra}
\begin{figure*}
    \centering
    \includegraphics[width=0.95\linewidth,angle=0]{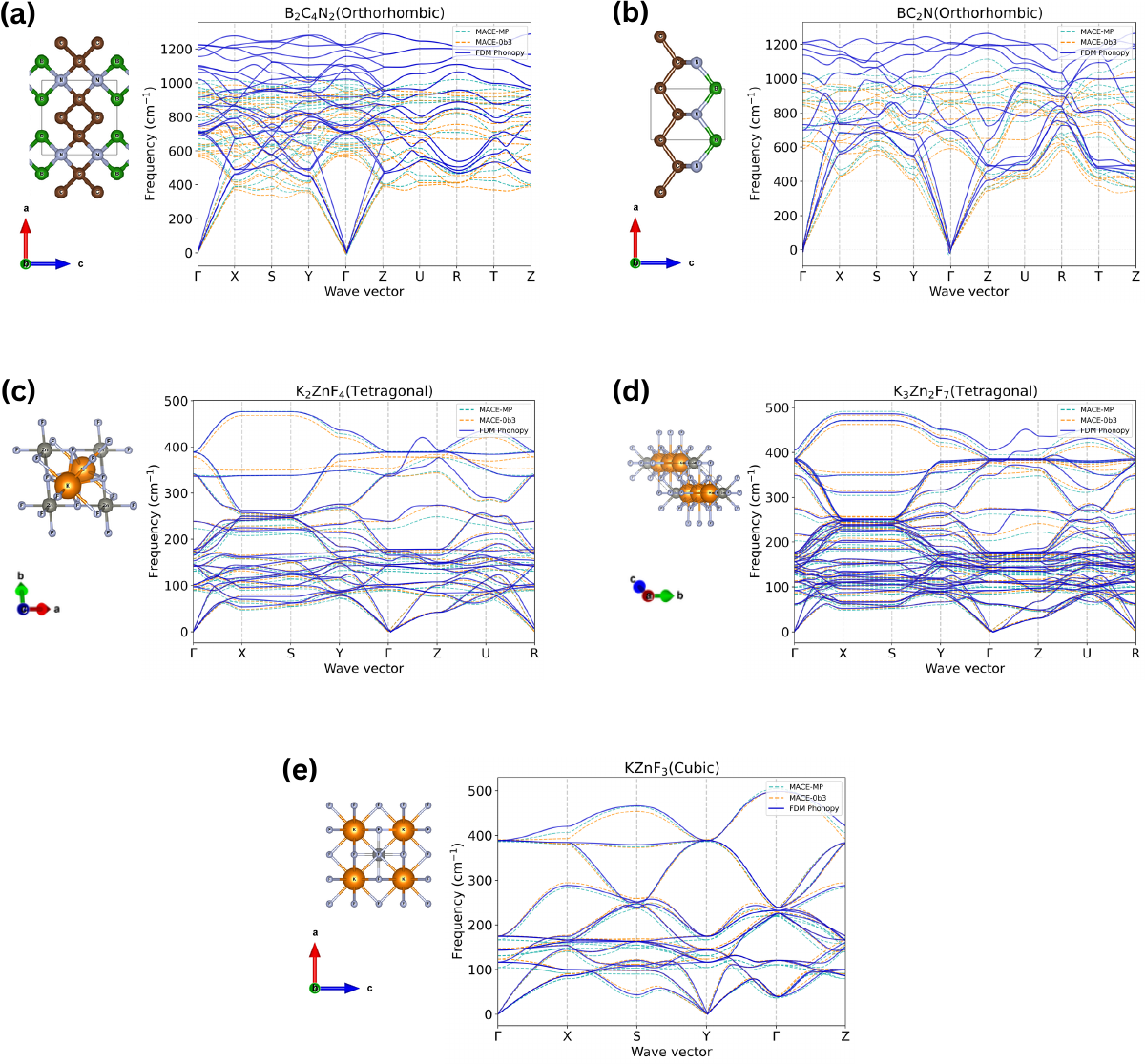}%
\caption{\label{fig:phonon_main}   
    Phonon spectra along high-symmetry paths comparing MACE models
    with FDM Phonopy for $2\times2\times2$ supercell:
    (a) $\mathrm{B_2C_4N_2}$ (Orthorhombic).
    (b) $\mathrm{BC_2N}$ (Orthorhombic),
    (c) $\mathrm{K_2ZnF_4}$ (Tetragonal),
    (d) $\mathrm{K_3Zn_2F_7}$ (Tetragonal), and
    (e) $\mathrm{KZnF_3}$ (Cubic).
}
\end{figure*}

\begin{figure*}
    \centering
    \includegraphics[width=0.95\linewidth,angle=0]{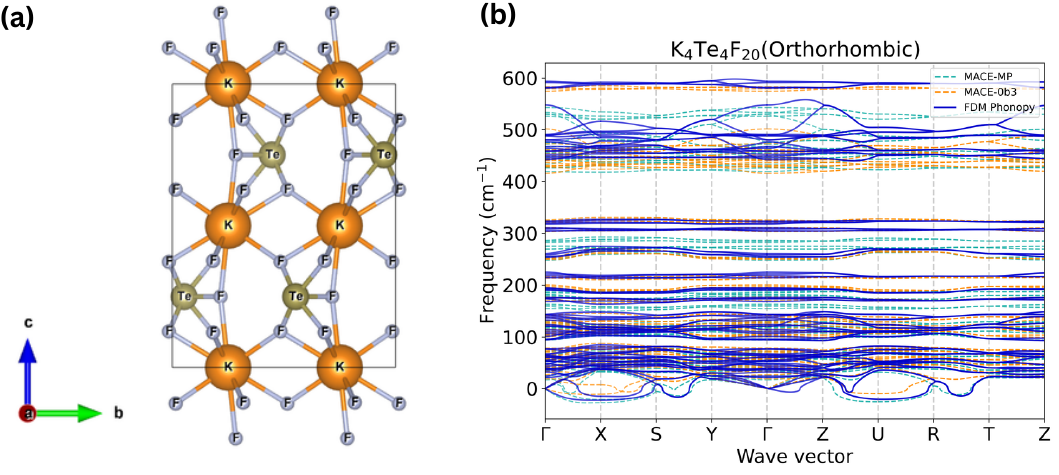}%
\caption{\label{fig:phonon_main2}
    DFT/PBE optimized orthorhombic crystal structure of \ce{K4Te4F20}.    
    Phonon spectra along high-symmetry paths comparing MACE models
    with FDM Phonopy for $2\times2\times2$ supercell.
}
\end{figure*}

Designing in materials science requires careful selection of elements to prevent irreversible compound decomposition. 
We performed FDM DFT calculations using the PBE functional as
described in Section \ref{method:dft} and carried out phonon calculations using Phonopy;
MACE-MP-0 and MACE-MP-0b3 foundational models
for the predicted materials given in Table \ref{tab:ternary_properties}.
Figure \ref{fig:phonon_main} exhibits dynamically stable phonon dispersion spectra with real frequencies for B-C-N and K-Zn-F ternary systems. 

Thermodynamically feasible conditions for formation energies coupled with stability
on the convex hull were studied for the distilled ternary materials.
Table \ref{tab:material_classes} elucidates the classification of the selected materials into 4
classes to understand the interplay between thermodynamic and phonon dynamical stability. 
Class 1 comprises of compositions that are stable on the hull with $E_{hull}=0$, and the phonon dispersion spectra exhibits dynamical stability throughout the high-symmetry path. 
Class 2 includes compositions that are thermodynamically stable ($E_{hull}$ = 0); however, they are dynamically unstable.
These compounds are stable at the $\Gamma$-point but show small negative frequencies away from $\Gamma$. 
Beyond Class 2, we list metastable materials possessing $E_{hull}$ > 0.025 eV/atom \cite{sun2016thermodynamic, aykol2018thermodynamic}. 
The high-energy metastable and dynamically stable materials are included in Class 3.
In general, such compounds may be thermodynamically driven to decompose into relatively stable phases below the hull; however, synthesis is possible using non-ambient methodologies. 
Lastly, class 4 consists of materials that are both thermodynamically and dynamically unstable.
Such materials rapidly decompose into lower phase constituents.
The phonon spectra highlight instability at the $\Gamma$-point and exhibit large negative frequencies.

The phonon band spectra of orthorhombic 
$\mathrm{B_2C_4N_2}$ and $\mathrm{BC_2N}$ crystal structures 
exhibit the highest recorded frequencies among the chosen materials, 
reflecting large force constants and stiffer C-C, C-N, and B-N bonds.
This is also correlated to the lighter atomic mass associated with each of
the ternary elements (B: 10.81; C: 12.01; N: 14.00). 
Further, lower variance in atomic mass reflects in the absence of phonon gaps between the optical and acoustic phonon branches. 

 In Mg-Si-N compositions, the presence of heavier elements weigh down
 the vibrational modes, shifting the frequency recorded in dispersion
 spectra (Supporting Information, Figures S15(e-g))
 to a lower value compared to lighter B-C-N compositions.
 $\mathrm{Mg_4Si_4N_8}$ exhibits most dense phonon spectra; followed by 
 $\mathrm{Mg_2Si_2N_4}$ and lastly, $\mathrm{MgSiN_2}$. 
 However, similar to $\mathrm{BC_2N}$ and $\mathrm{B_2C_4N_2}$, Mg-Si-N depicts very little 
 phonon gaps across all three crystal symmetries.

 The perovskite lattice system with an ionic framework and fluoride lattices
 of K-Mg-F materials exhibit lower force constants and operate at
 decreased vibrational frequencies compared to the covalent systems
 in both $\mathrm{K_2MgF_4}$ and $\mathrm{KMgF_3}$ compositions.
 The phonon dispersion spectra is associated with noticeable
 phonon gaps between the optical modes, particularly between
 300 cm$^{- 1}$ and 400 cm$^{- 1}$ in both tetragonal and
 cubic symmetries (Supporting Information, Figures S15(c-d)). 

 \begin{table}[t]
 \centering
 \small 
 \setlength{\tabcolsep}{2.5pt} 
 \caption{Classifications of predicted materials based on thermodynamic and dynamical stability.
         Formation energies ($E_f$, eV/atom) calculated from 
         DFT/PBE optimized geometries applying anionic corrections\cite{wang2021framework},
         and energy above hull ($E_{hull}$, eV/atom)
         calculated using {\texttt{pymatgen}}.
}
 \label{tab:material_classes}
 \renewcommand{\arraystretch}{1.2}
 
 \begin{tabular}{c l c c c c}
 \toprule
 \textbf{Class} & 
 \textbf{Composition} & 
 \shortstack[1]{\textbf{$E_f$}} &
 \shortstack[1]{\textbf{$E_{hull}$}} \\
 \midrule
 \multirow{8}{*}{\shortstack{\textbf{1}\\ Thermodynamically\\ stable;\\ dynamically stable}}
   & $\mathrm{KMgF_3}$        & -3.557 & 0 \\
   & $\mathrm{K_2MgF_4}$      & -3.391 & 0 \\
   & $\mathrm{K_2ZnF_4}$      & -2.872 & 0 \\
   & $\mathrm{K_3Zn_2F_7}$    & -2.852 & 0 \\
   & $\mathrm{KZnF_3}$        & -2.821 & 0 \\
   & $\mathrm{K_2Ca_2Br_6}$   & -2.163 & 0 \\
   & $\mathrm{Mg_4Si_4N_8}$   & -1.368 & 0 \\
 \midrule
 \shortstack{\textbf{2}\\ Thermodynamically\\ stable;\\ dynamically unstable}
   & $\mathrm{K_4Te_4F_{20}}$ & -2.714 & 0 \\
 \midrule
 \multirow{3}{*}{\shortstack{\textbf{3}\\ High-energy\\ metastable;\\ dynamically stable}}
   & $\mathrm{Mg_2Si_2N_4}$   & -1.339 & 0.0292\\
   & $\mathrm{MgSiN_2}$       & -1.087 & 0.2898\\
   & $\mathrm{BC_2N}$         & -0.193 & 0.5095\\
   & $\mathrm{B_2C_4N_2}$     & -0.188 & 0.5146\\
 \midrule
 \multirow{3}{*}{\shortstack{\textbf{4}\\ High-energy\\ metastable;\\ dynamically unstable}}
     & $\mathrm{KCaCl_3}$     & -2.627 & 0.0347\\
     & $\mathrm{KCaBr_3}$     & -1.966 & 0.0980\\
     &&&\\
 \bottomrule
 \end{tabular}
 \end{table}

Figures \ref{fig:phonon_main}(c-e) depict the phonon dispersion spectra
for the three compositions of K-Zn-F material. The spectra are dynamically
stable across the high-symmetry paths. The lower vibrational modes are
associated with heavier Zn and K atoms. The tetragonal systems
$\mathrm{K_2ZnF_4}$ and $\mathrm{K_3Zn_2F_7}$ have strikingly similar
phonon dispersion patterns, however, they differ in the number of
vibrational modes present. 
$\mathrm{K_2ZnF_4}$ and $\mathrm{K_3Zn_2F_7}$ 
possess 14 and 24 atoms respectively.
Ultimately, the systems generate 42 and 72 phonon modes, respectively.
A distinct phonon gap is observed between 280 cm$^{-1}$ and 350 cm$^{-1}$ range.
The cubic $\mathrm{KZnF_3}$ system with 5 atoms per unit cell possesses
15 phonon branches resulting in a  well-spaced phonon spectra. The comparison
of the phonon dispersion spectra of K-Mg-F vs K-Te-F vs K-Zn-F materials
also highlights the Te-driven symmetry-distortion aspect.

 DFT/PBE optimized structure of $\mathrm{K_4Te_4F_{20}}$
 is given in Figure \ref{fig:phonon_main2}(a).
 Phonon spectra of $\mathrm{K_4Te_4F_{20}}$ (Figure \ref{fig:phonon_main2}(b))
 exhibits dynamical stability at $\Gamma$ point.
 Along high-symmetry paths $\Gamma$ - X - S - Y - $\Gamma$ - Z - U - R - T - Z,
 most of the phonon frequencies are real (positive) starting
 from 0 THz at $\Gamma$ starting point. The $\mathrm{K_4Te_4F_{20}}$ unit cell
 possesses the space group $Pbcm$ (space group number 57\cite{zhou2026electronegativity})
 which is a primitive orthorhombic lattice (P).
 In such a cell, there are 4 formula units
 per unit cell (Z=4) giving a total atom count of 28 atoms yielding
 84 phonon branches. The system thus, results in denser spectra with closely
 spaced dispersion curves due to larger unit cell
 (lattice parameters in Supporting Information, Table S2)
 and reduced symmetry (lifts degeneracy). 
The spectra showcases distinct phonon band gaps. Low-frequency bands near
5THz are dominated by the movements of heavier cations K$^{+}$ ions and Te atoms. 
Mid-to-high bands are purely accounted to stretching and bending vibrations of
lighter F$^{-}$ ions mainly complexing with Te as TeF$_5^{-}$. Wide phonon gaps
are mainly accounted to the extreme mass difference and distinct force constants.
The branches from 3.0 - 10.0 THz are relatively flat signifying localized
vibrations and ionic bonding characteristics.
Wide phonon gaps (6.5 - 7.5 THz, 10.0 - 13.0 THz) are typically attributed
to large difference in the atomic masses of K, Te and F resulting in
distinction in their vibrational frequencies. High-frequency modes around
17.8 THz signify light-atom high-frequency stretching vibrations.
At the $\Gamma$ point 3 acoustic modes originate that correspond to
translational symmetry. Further, the material operates in the
$\Gamma$-stable phase coupled with a lower-symmetry charge-density
wave distortion, not reported earlier. Soft phonon modes in a dynamically unstable and
translationally symmetric phonon phase may favour the subsistence
of a lower symmetry, low-energy structure\cite{kayastha2021high}.
A higher-symmetry structure with negative frequency may exist beyond
ambient conditions\cite{yang2020assessment}. 

Lastly, phonon dispersion spectra for $\mathrm{K_2Ca_2Br_6}$, $\mathrm{KCaBr_3}$ and
$\mathrm{KCaCl_3}$ are presented in the
Supporting Information, Figures S15(a-b) and Figure S15(h), 
respectively for K-Ca-Br and K-Ca-Cl ternary systems.
As the number of atoms per unit cell decreases from orthorhombic to monoclinic
crystal structure, the graph moves from being dense with
overlapping phonon branches in $\mathrm{K_2Ca_2Br_6}$ to fewer branches in monoclinic $\mathrm{KCaBr_3}$.
Evidently, the phonon spectra for $\mathrm{KCaBr_3}$ possesses
$\sim$50cm$^{-1}$ lesser vibrational frequency compared to $\mathrm{KCaCl_3}$.
K-Ca-Br exhibits a prominent phonon gap between 120 cm$^{-1}$ to 175 cm$^{-1}$ in both
$\mathrm{K_2Ca_2Br_6}$ and $\mathrm{KCaBr_3}$ symmetries. 
The halide-perovskite framework is found to depend on the interaction strength between
the halide anion and A-site cation\cite{wu2025weak}. 
Further, the 
crystal symmetry of $\mathrm{KCaCl_3}$ reflects greater anharmonicity.
The soft phonon modes 
are expected to undergo
octahedral tilting and transitioning to lower-symmetry phase.
The disturbed spectra associated with $\mathrm{KCaCl_3}$ is thus,
explained as the manifestation of this dynamic disorder\cite{huang2014lattice}.

\section{Conclusions}
U(WBG) semiconductors are increasingly being explored for the development of advanced optoelectronics.
In the current study, we have built a transfer-learning-assisted deep autoencoder framework for efficiently using the $matminer$ library as a data mining and feature engineering tool.
Our \modn framework can use both compositional and structural features. 
While \modn makes use of training the encoder unsupervised with a large, standard MP dataset and builds a pre-trained model, during fine-tuning the neural architecture is further optimized with task-specific prediction heads to capture diverse properties, from thermodynamic to electronic to mechanical, across various small datasets.
Regression prediction metric MAE of $~$0.07--0.4 eV/atom for formation-energy and
classification metric AUC of 0.892$\pm$0.073 for WBG classification demonstrate our transfer learning model generalizes effectively despite varying sample sizes and material chemistry.
A filtering scheme where (U)WBG ternary materials with formation energy $\le$ 0.2 eV/atom, satisfying both mechanical hardness and softness regimes, resulted in materials systems, such as, B-C-N, Mg-Si-N, K-Mg/Zn/Te-F, and K-Ca-Cl/Br, with satisfactory
prediction accuracy.
DFT validation, using structure optimization and phonon calculations, was performed for predicted candidates.
Additionally, these materials are classified into categories of ductility and brittleness and then further assessed using a convex hull.
  Our proposed classification scheme for materials based on their
  interplay between thermodynamic and phonon dynamical stability
  demonstrates: 
  (i) The equivariant MACE models showcase great acceptance
  for DFT/PBE derived phonon dispersions signifying their
  efficiency to evaluate local environments and compute frequencies
  for a fraction of computational cost.
  (ii) Significant variance in K-M-F (M=Zn/Te/Mg) highlights
  Te-driven symmetry distortion favouring subsistence of
  low-symmetry, low-energy structure.
  (iii) K-Ca-X (X=Cl/Br) interestingly reveals greater anharmonicity for
  KCaCl$_3$ compared to KCaBr$_3$, accounted to
  geometry-specific phase transformations along 2-face
  diagonals in the unit cell.
  Thus, classification led detection of low/high metastable and
  dynamic stability functions as a deciding parameter to evaluate
  kinetic energy barriers, thus, eliminating decomposition-positive
  compositions. 
  With this validation strategy we have shown that
  our \modn predictions are robust and scalable.
  \vspace{1.0cm}

  {\noindent\normalfont\small\bfseries SUPPLEMENTARY MATERIAL}\vspace{0.4cm}\\
  See Supporting Information for additional details on
  data distribution,
  prediction accuracies,
  potential ternary material systems' description,
  model performances depicted in triangular graphs, and
  phonon spectra.

  \begin{acknowledgments}
  SR thanks the support of Mahindra University-Virginia Tech
  Interdisciplinary Advanced Research Center for Transformative Technologies,
  under Project No. MU-VT IARCT$^{2}$/TA-AIML/2025/14.
  RR acknowledges the support of the Department of Atomic Energy, Government
  of India, under Project Identification No.~RTI~4007.
  \end{acknowledgments}
  \vspace{1.0cm}

  {\noindent\normalfont\small\bfseries DATA AVAILABILITY}\vspace{0.4cm}\\
  Upon further revision the final code and data will be
  made publically available at the GitHub repository:
  \href{https://github.com/rshampa/matminerTL}{https://github.com/rshampa/matminerTL}.
  \vspace{1.0cm}
 
  {\noindent\normalfont\small\bfseries REFERENCES}
  \bibliography{literature}
 \end{document}

\maketitle
%\doublespacing
%\section{Data distribution}
%%===============================================================
 \begin{figure}[!ht]
 \subfloat[]{\includegraphics[width=0.50\textwidth]{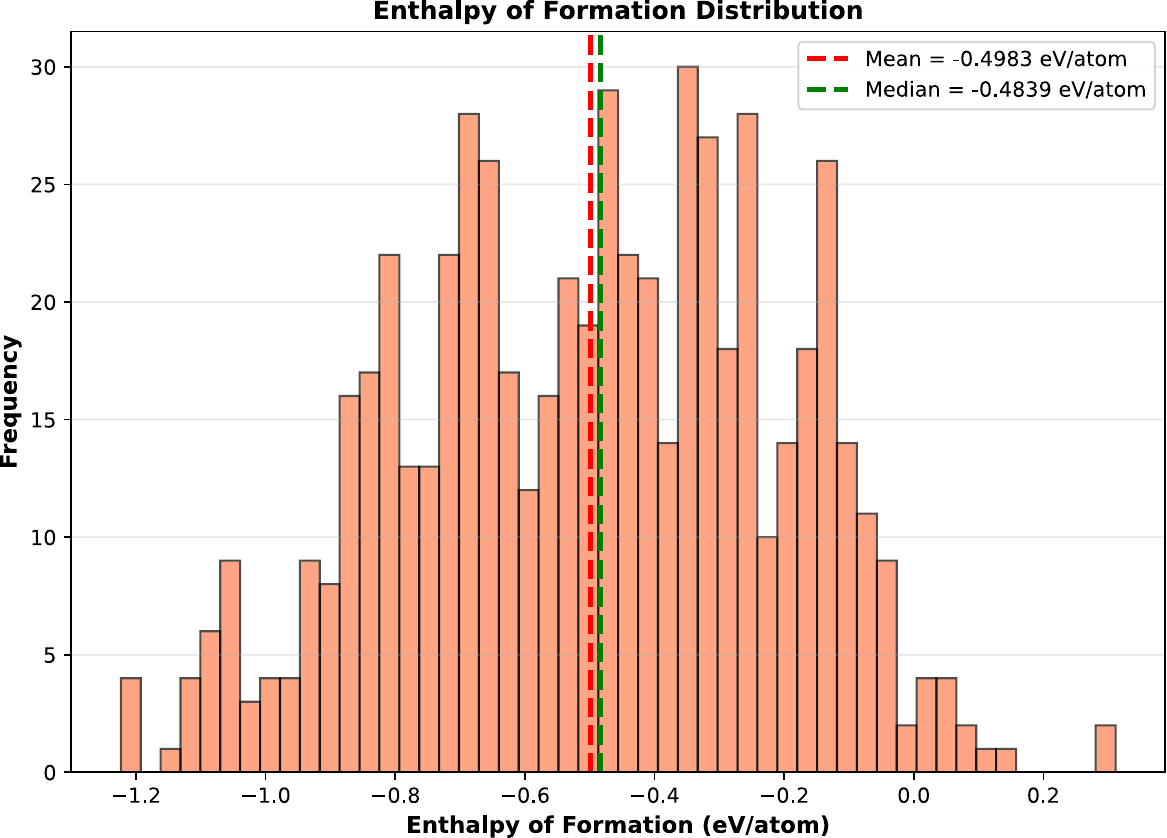}}
 \subfloat[]{\includegraphics[width=0.50\textwidth]{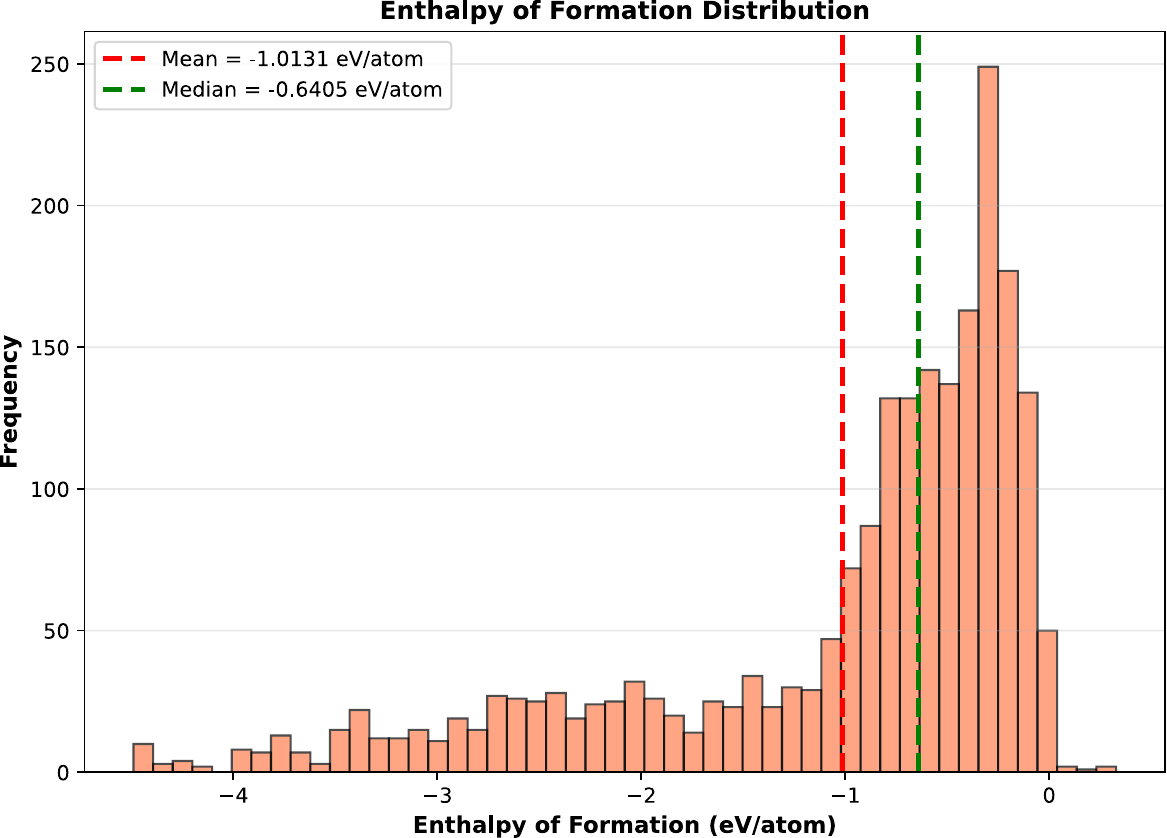}}
 \caption{\label{fig:eform}
     Data distribution, enthalpy of formation from various datasets:
     (a) expt$\_$formation$\_$enthalpy
     (b) expt$\_$formation$\_$enthalpy$\_$kingsbury 
     }
 \end{figure}
%%===============================================================
%%===============================================================
 \begin{figure}[!ht]
 \subfloat[]{\includegraphics[width=0.50\textwidth]{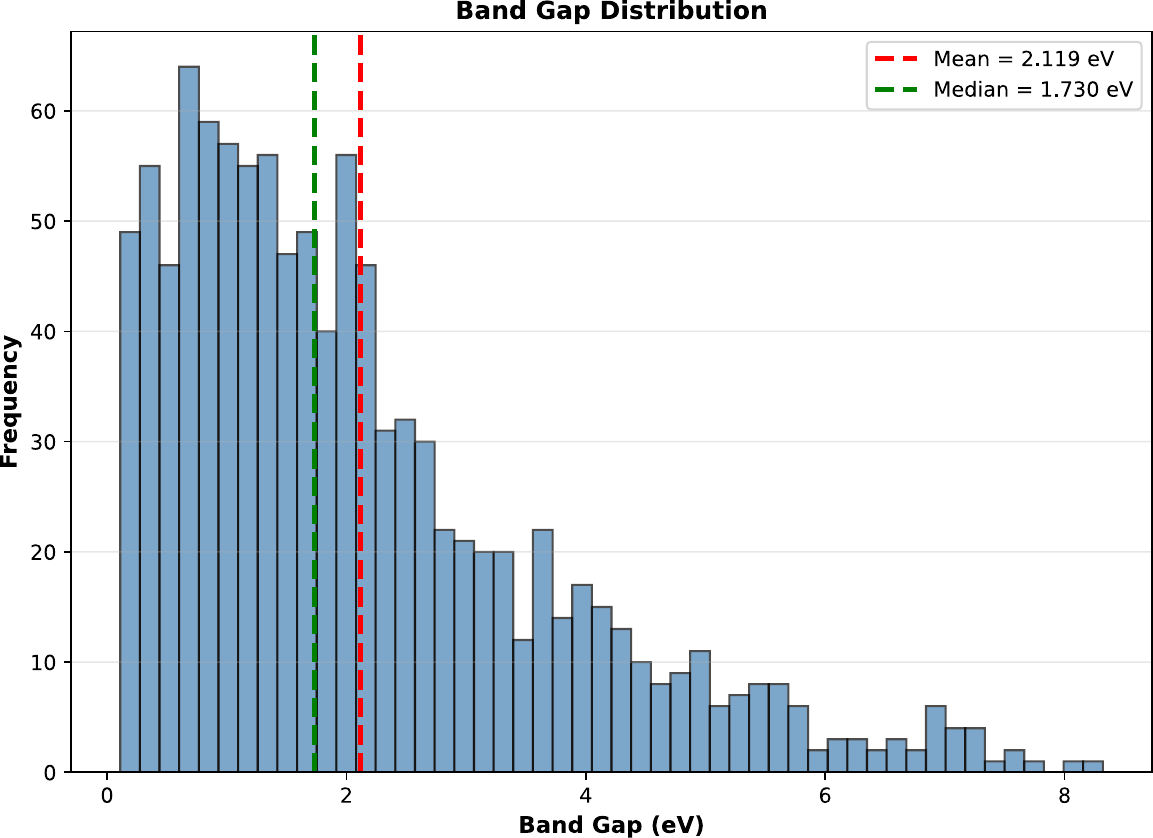}}
 \subfloat[]{\includegraphics[width=0.50\textwidth]{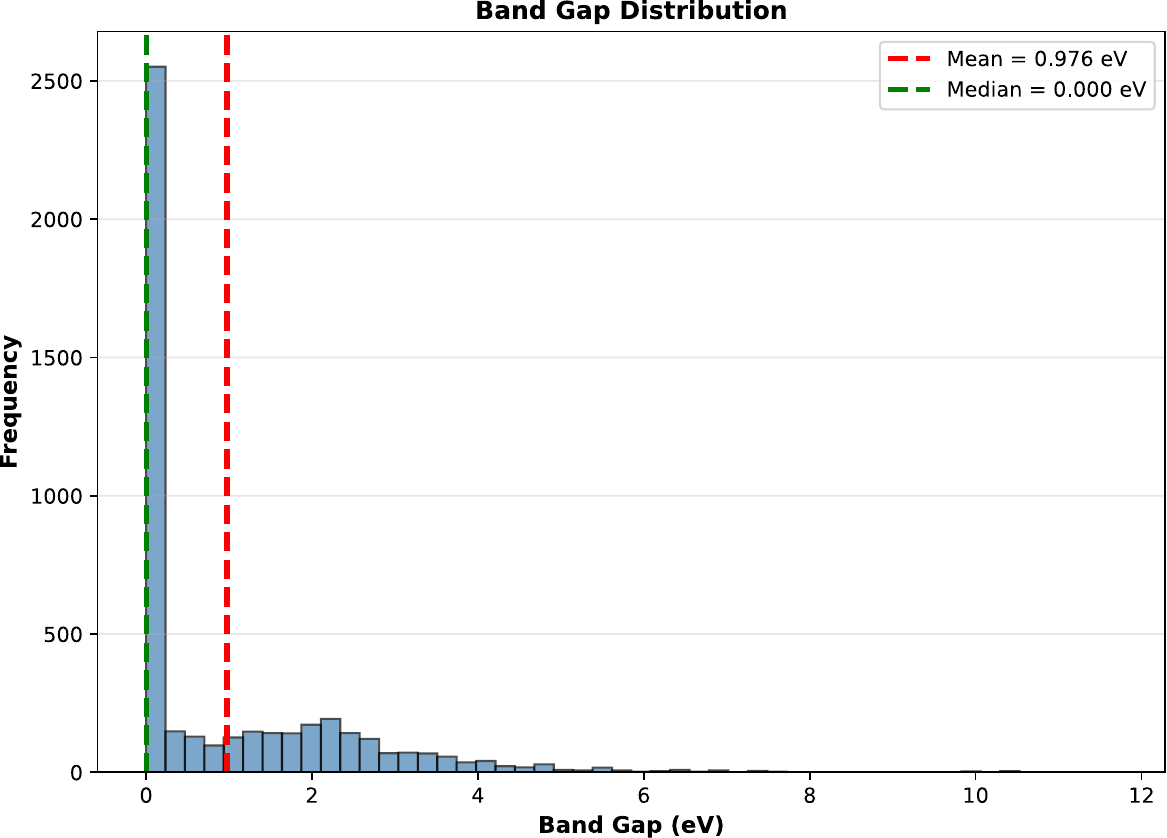}}
 \caption{\label{fig:egap}
     Data distribution, band-gap from various datasets:
     (a) dielectric$\_$constant 
     (c) expt$\_$gap$\_$kingsbury
     }
 \end{figure}
%%===============================================================
%%===============================================================
 \begin{figure}[!ht]
 \includegraphics[width=0.95\textwidth]{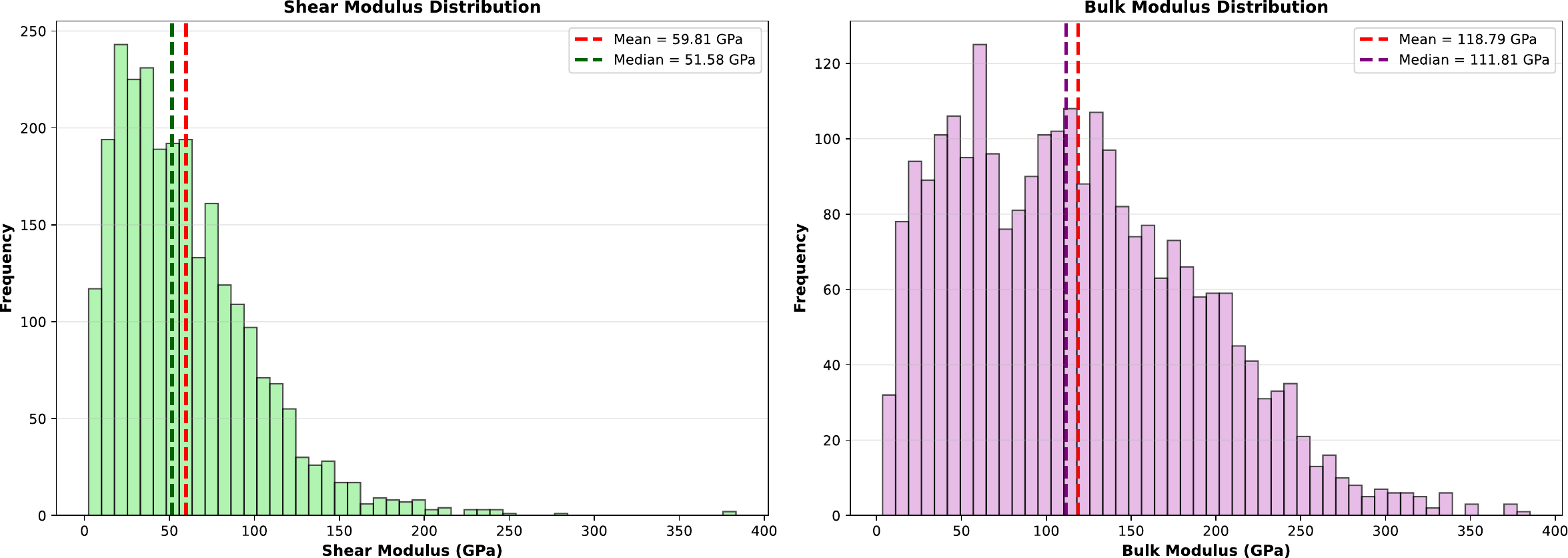} 
 \caption{\label{fig:gvmoduli}
     Data distribution, (left) shear modulus, and (right) bulk modulus:
     brgoch$\_$superhard$\_$training 
     }
 \end{figure}
%%===============================================================
%%===============================================================
 \begin{figure}[!ht]
 \includegraphics[width=0.95\textwidth]{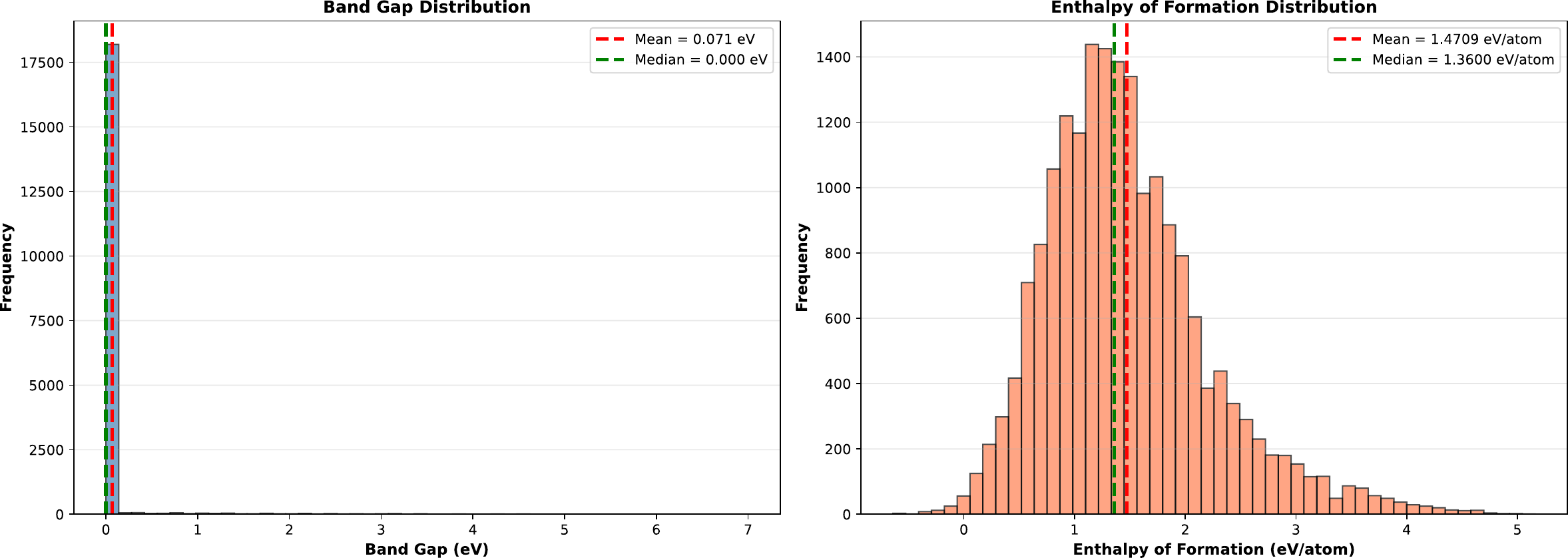}
 \caption{\label{fig:castelli}
     Data distribution, band-gap and enthalpy of formation:
     castelli$\_$perovskites 
     }
 \end{figure}
%%===============================================================
%%===============================================================
 \begin{figure}[!ht]
 \includegraphics[width=0.95\textwidth]{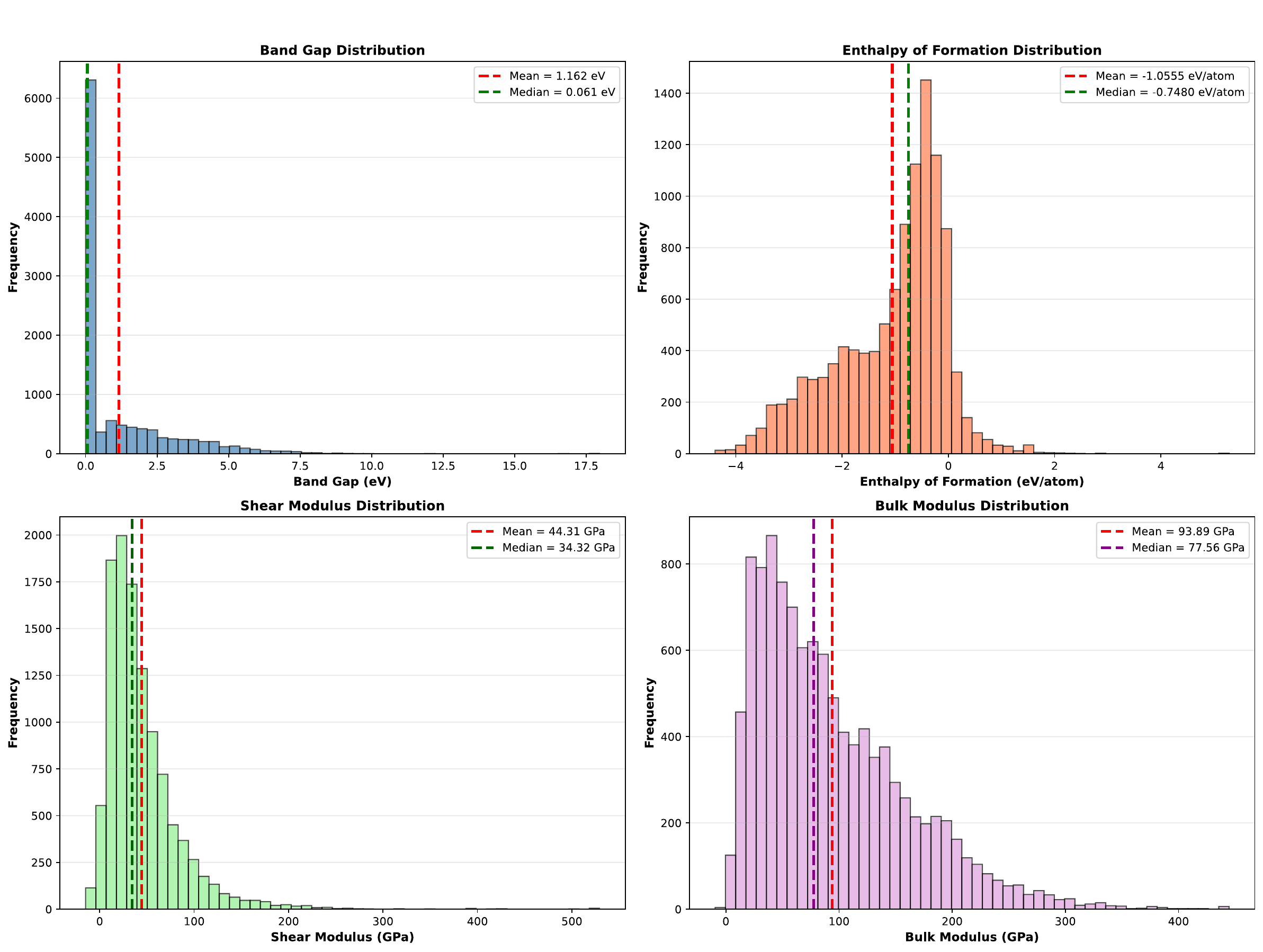}
 \caption{\label{fig:jarvis}
     Data distribution, band-gap, enthalpy of formation, shear modulus and bulk modulus:
     jarvis$\_$dft$\_$3d
     }
 \end{figure}
%%===============================================================
%% R2 and PC for regression
%\section{Model performance}
%%===============================================================
 \begin{figure}[p]
 \subfloat[]{\includegraphics[width=0.50\textwidth]{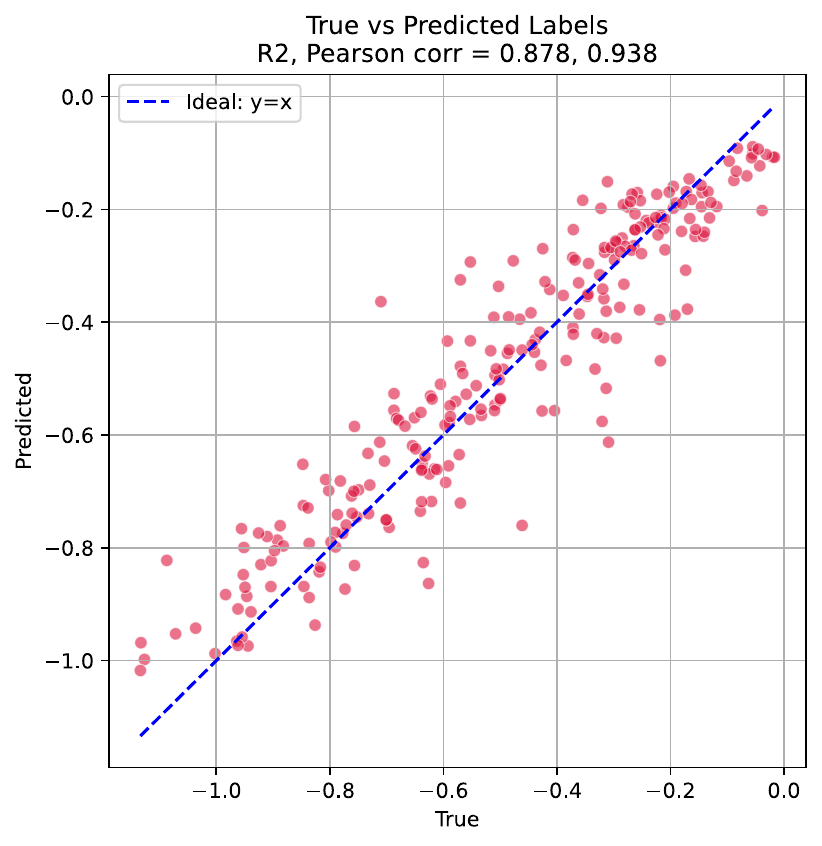}}
 \subfloat[]{\includegraphics[width=0.49\textwidth]{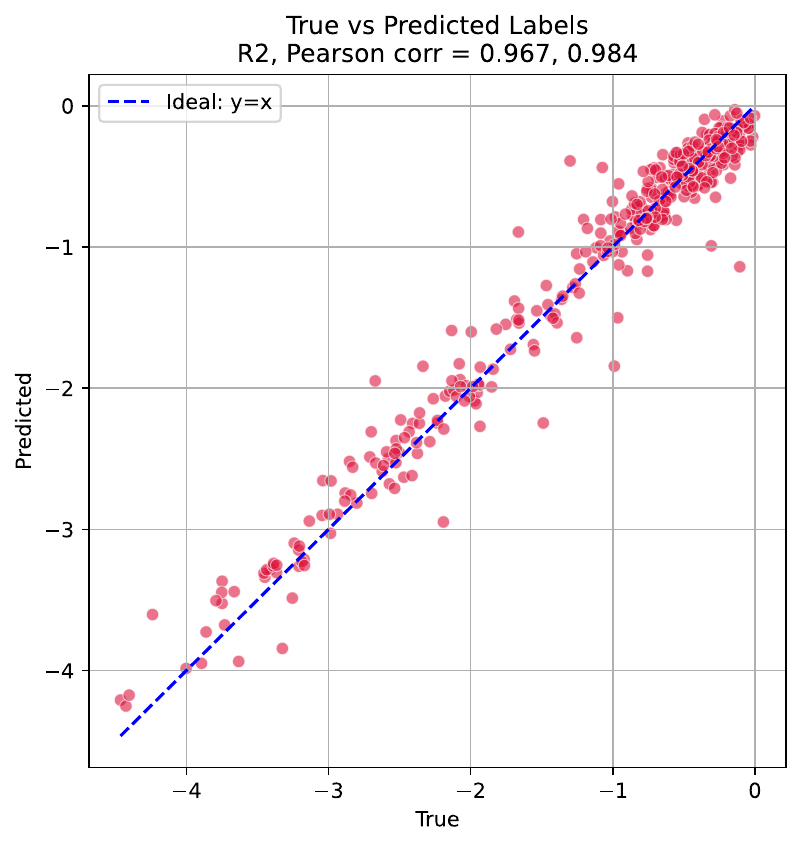}}

 \subfloat[]{\includegraphics[width=0.50\textwidth]{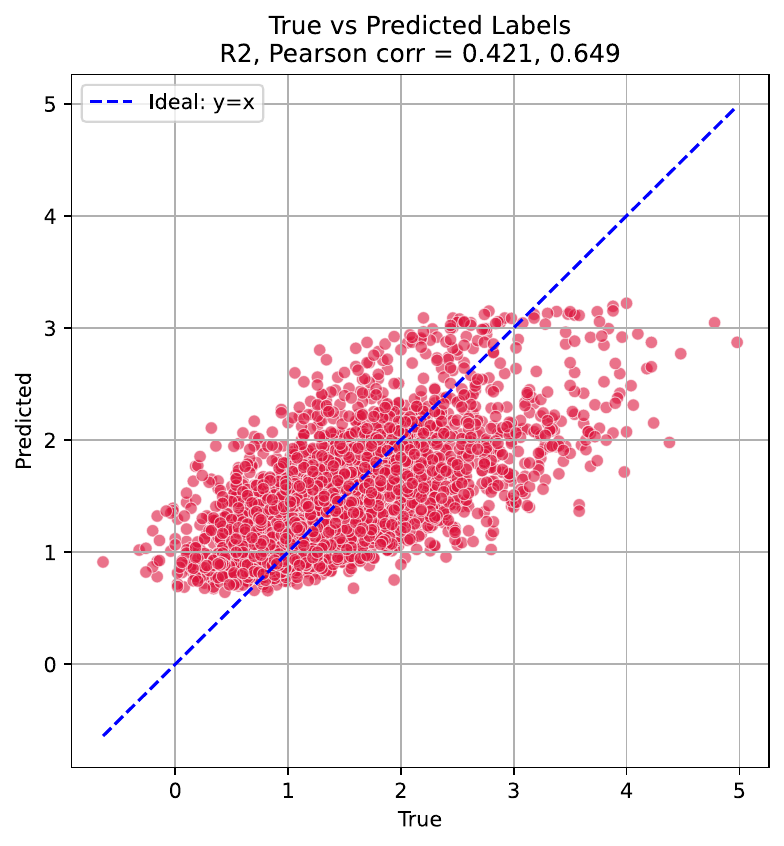}}
 \subfloat[]{\includegraphics[width=0.49\textwidth]{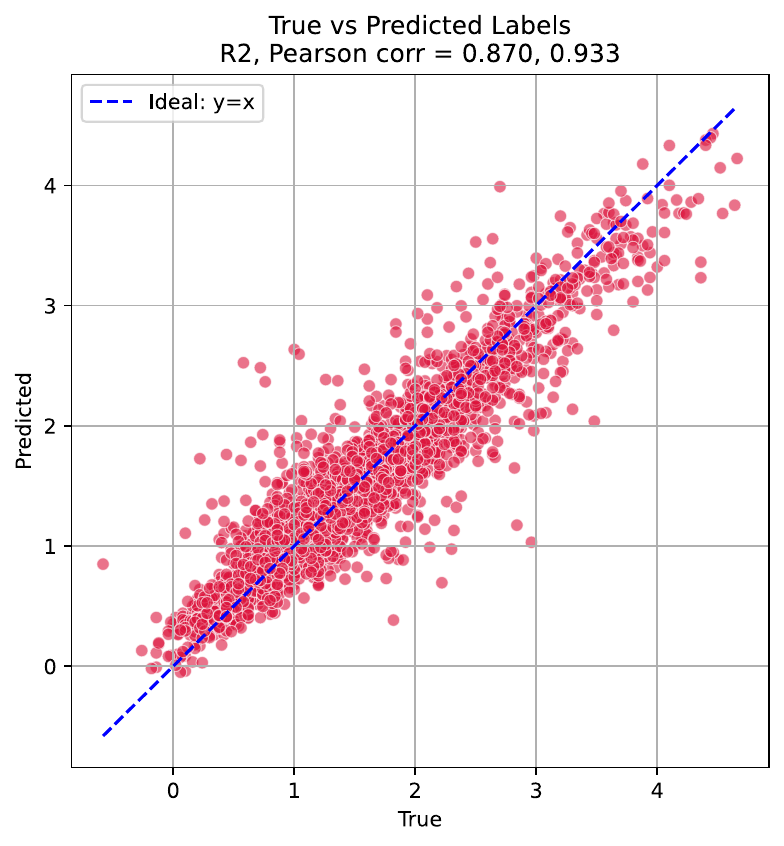}}
 \caption{\label{fig:reg_perf_eform}
     Continues$\ldots$
     }
 \end{figure}
 \begin{figure}[p]
 \ContinuedFloat
 \subfloat[]{\includegraphics[width=0.50\textwidth]{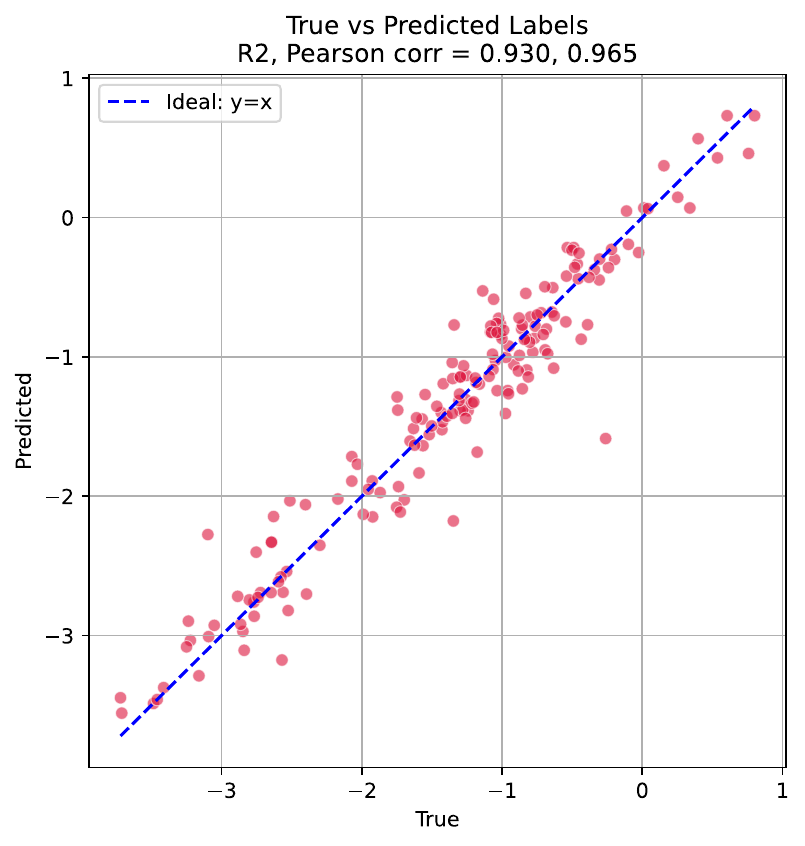}}
 \caption{%\label{fig:reg_perf_eform}
     Prediction of formation energy using compositional features explicitly stated otherwise:
     Comparison of DL model performance metrics (R$^{2}$ and Pearson correlation coefficients) for datasets 
     (a) expt$\_$formation$\_$enthalpy,
     (b) expt$\_$formation$\_$enthalpy$\_$kingsbury,
     (c) castelli$\_$perovskites,
     (d) castelli$\_$perovskites (compositional + structural features),
     (e) AFLOW.
     }
 \end{figure}
%%===============================================================
%%===============================================================
 \begin{figure}[p]
 \subfloat[]{\includegraphics[width=0.50\textwidth]{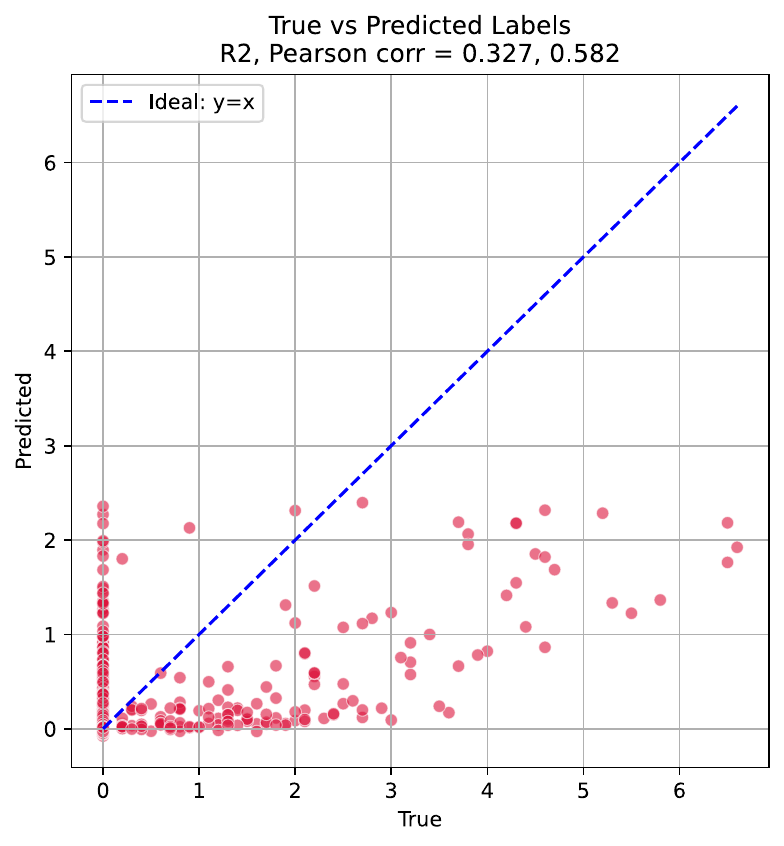}}
 \subfloat[]{\includegraphics[width=0.49\textwidth]{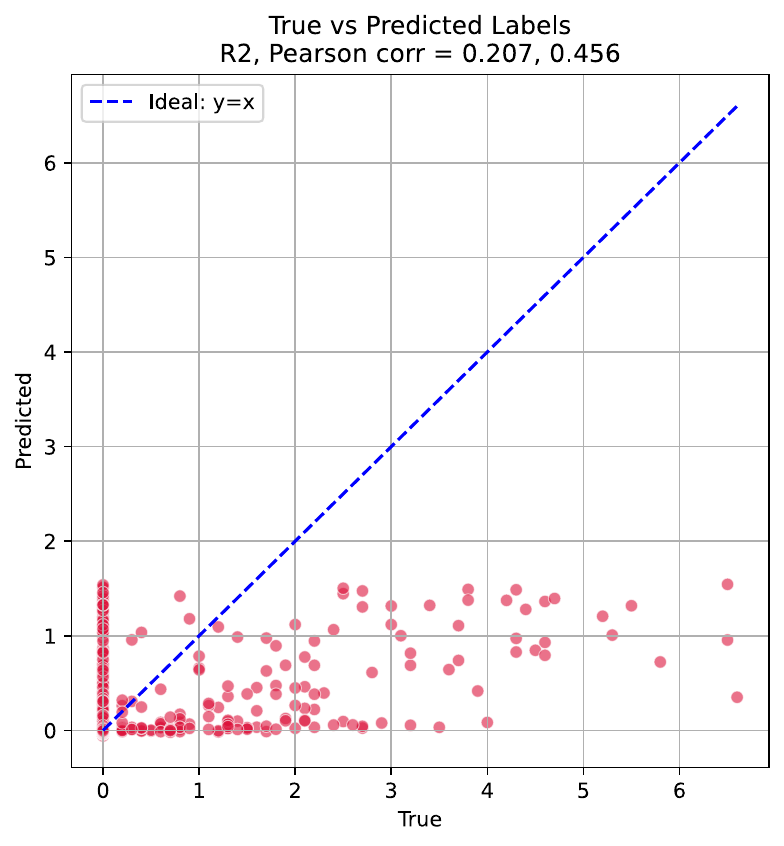}}

 \subfloat[]{\includegraphics[width=0.50\textwidth]{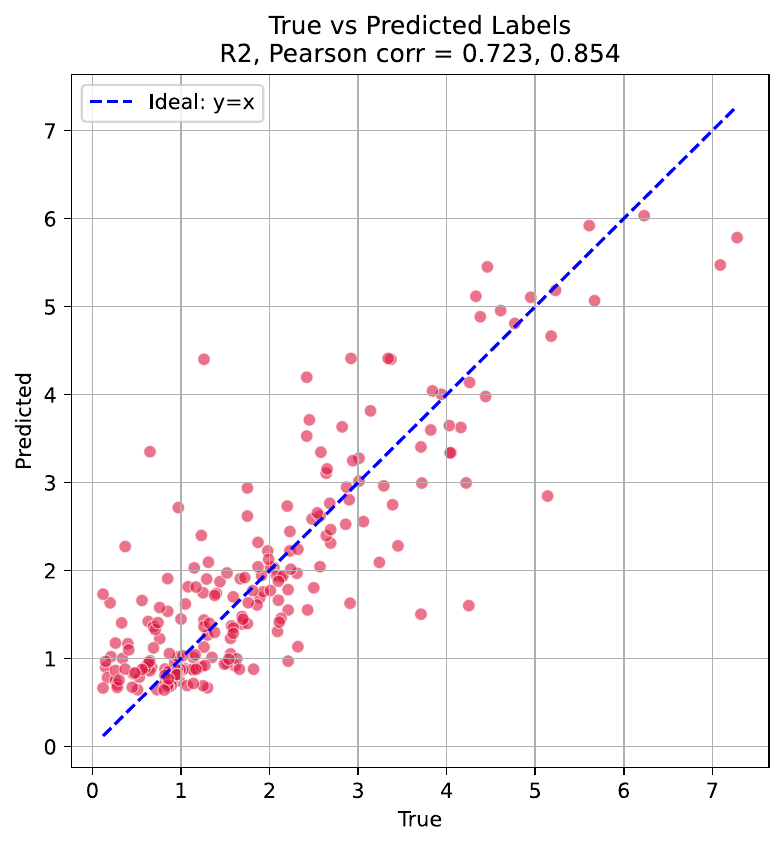}}
 \subfloat[]{\includegraphics[width=0.49\textwidth]{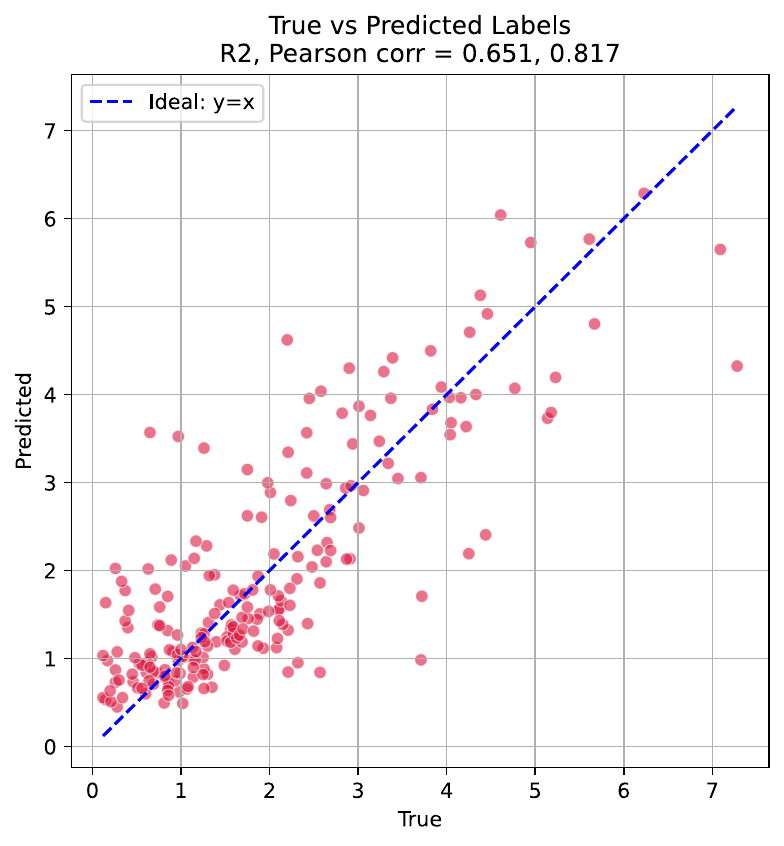}}
 \caption{\label{fig:reg_perf_gap}
     Continues$\ldots$
     }
 \end{figure}
 \begin{figure}[p]
 \ContinuedFloat
 \subfloat[]{\includegraphics[width=0.50\textwidth]{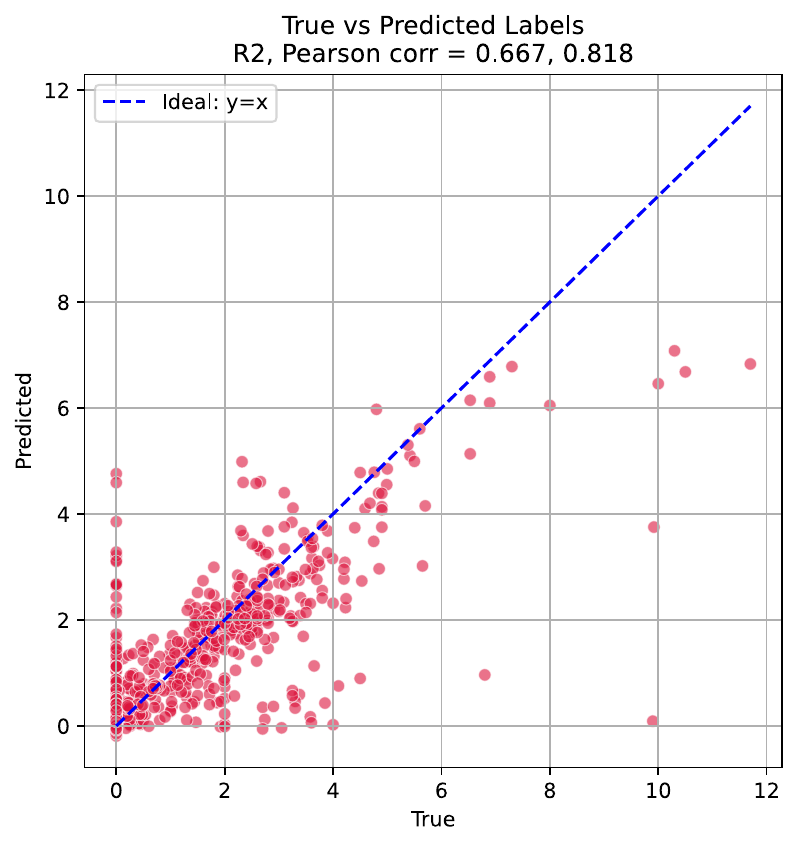}}
 \caption{%\label{fig:reg_perf_eform}
     Prediction of band gap using compositional features explicitly stated otherwise:
     Comparison of DL model performance metrics (R$^{2}$ and Pearson correlation coefficients) for datasets 
     (a) castelli$\_$perovskites,
     (b) castelli$\_$perovskites (compositional + structural features),
     (c) dielectric$\_$constant,
     (d) dielectric$\_$constant (compositional + structural features),
     (e) expt$\_$gap$\_$kingsbury
     }
 \end{figure}
%%===============================================================
%%===============================================================
 \begin{figure}[!ht]
 \subfloat[]{\includegraphics[width=0.50\textwidth]{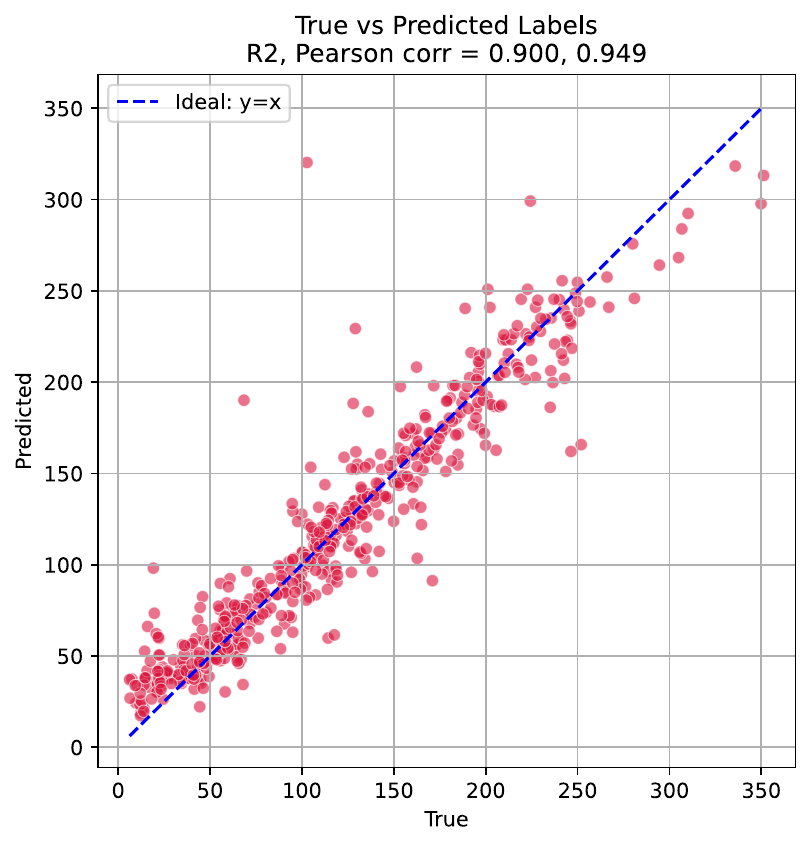}}
 \subfloat[]{\includegraphics[width=0.50\textwidth]{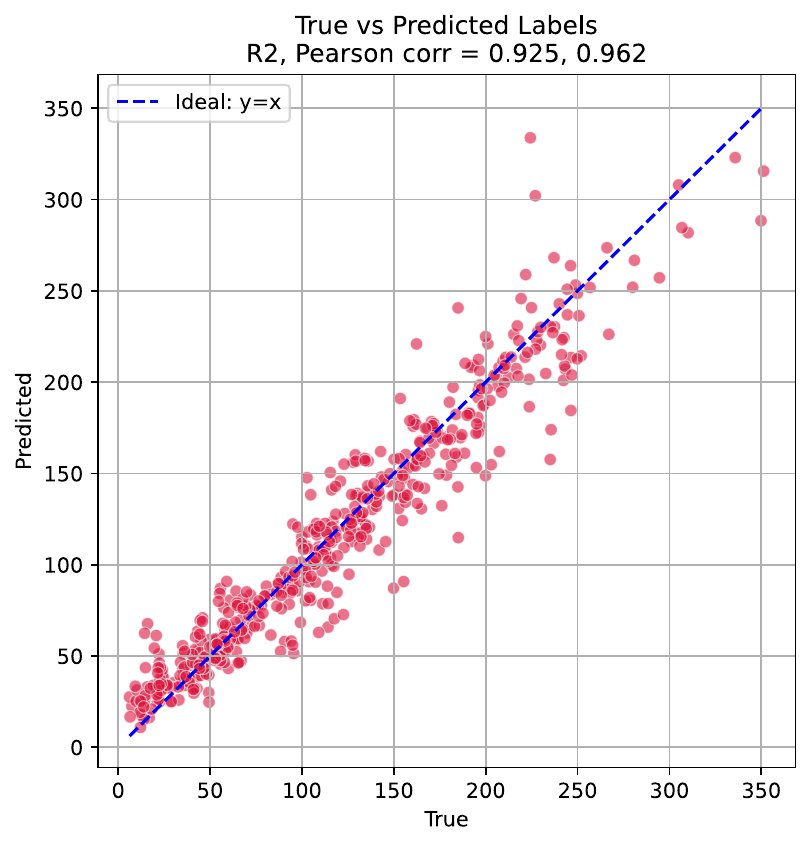}}
 \caption{\label{fig:reg_perf_bulk}
     Prediction of bulk modulus:
     Comparison of DL model performance metrics (R$^{2}$ and Pearson correlation coefficients) for 
     brgoch$\_$superhard$\_$training dataset using
     (a) compositional features,
     (b) compositional + structural features.
     }
 \end{figure}
%%===============================================================
%%===============================================================
 \begin{figure}[!ht]
 \subfloat[]{\includegraphics[width=0.50\textwidth]{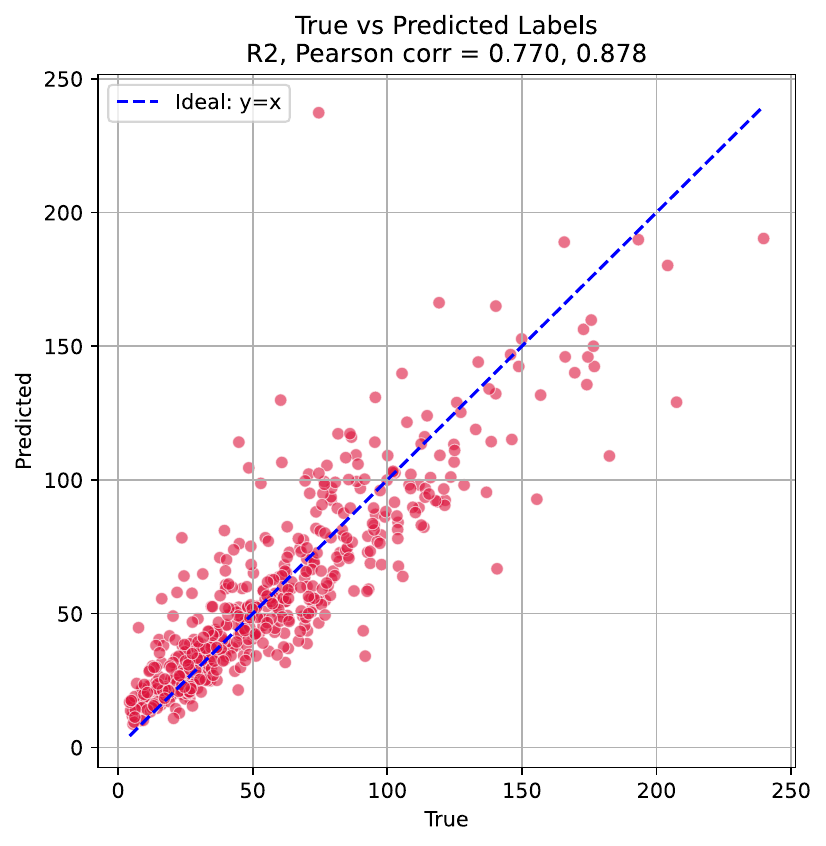}}
 \subfloat[]{\includegraphics[width=0.50\textwidth]{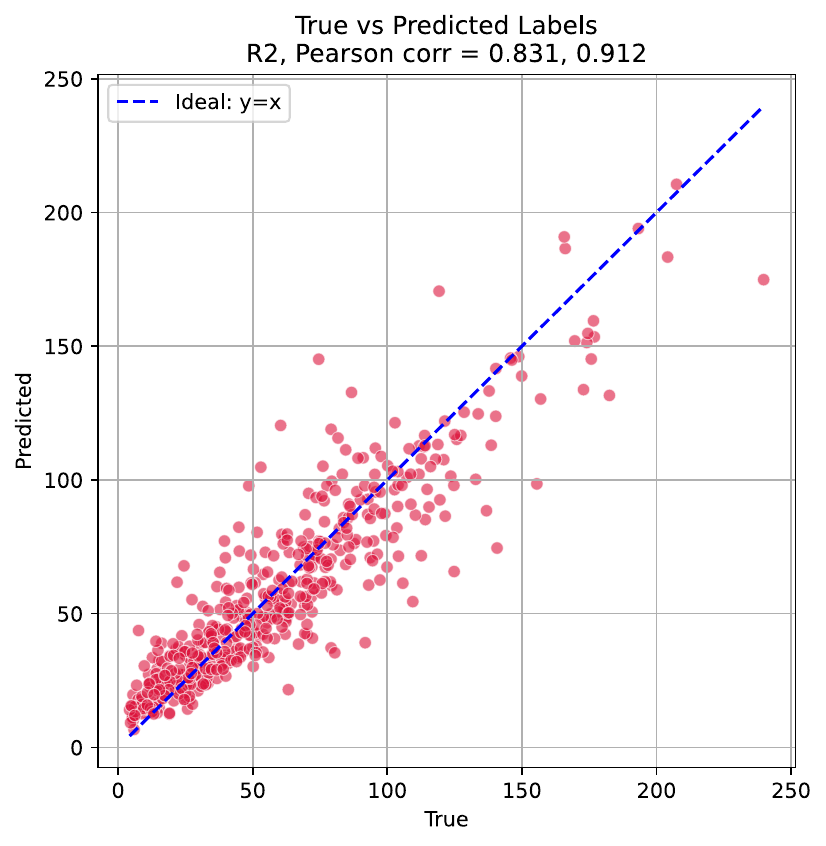}}
 \caption{\label{fig:reg_perf_shear}
     Prediction of shear modulus:
     Comparison of DL model performance metrics (R$^{2}$ and Pearson correlation coefficients) for 
     brgoch$\_$superhard$\_$training dataset using
     (a) compositional features,
     (b) compositional + structural features.
     }
 \end{figure}
%%===============================================================
%% Outliers removal
%%===============================================================
 \begin{figure}[!ht]
 \subfloat[]{\includegraphics[width=0.47\textwidth]{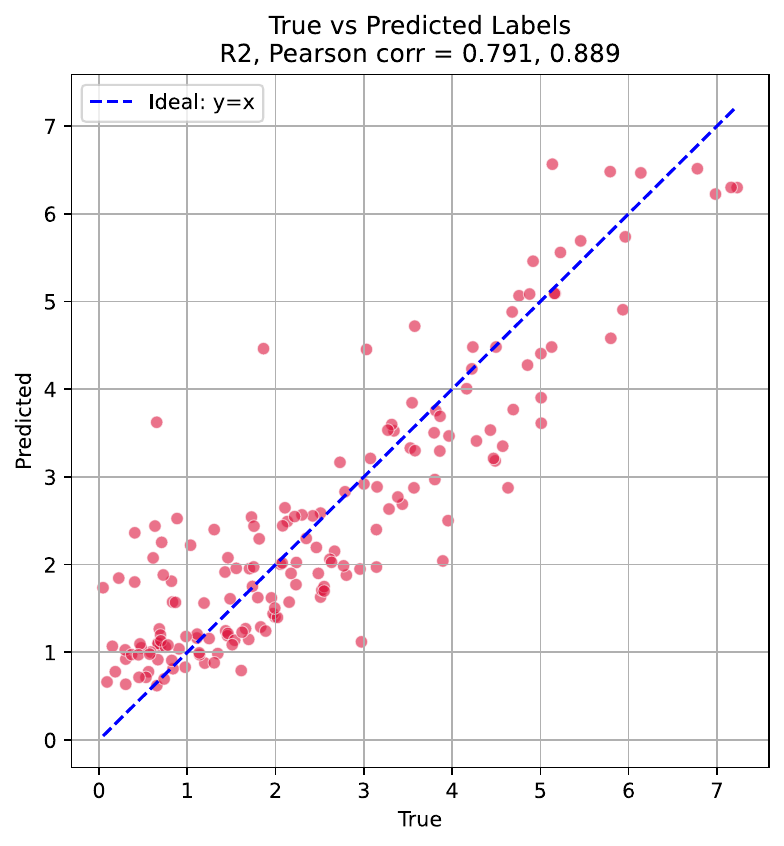}}
 \subfloat[]{\includegraphics[width=0.50\textwidth]{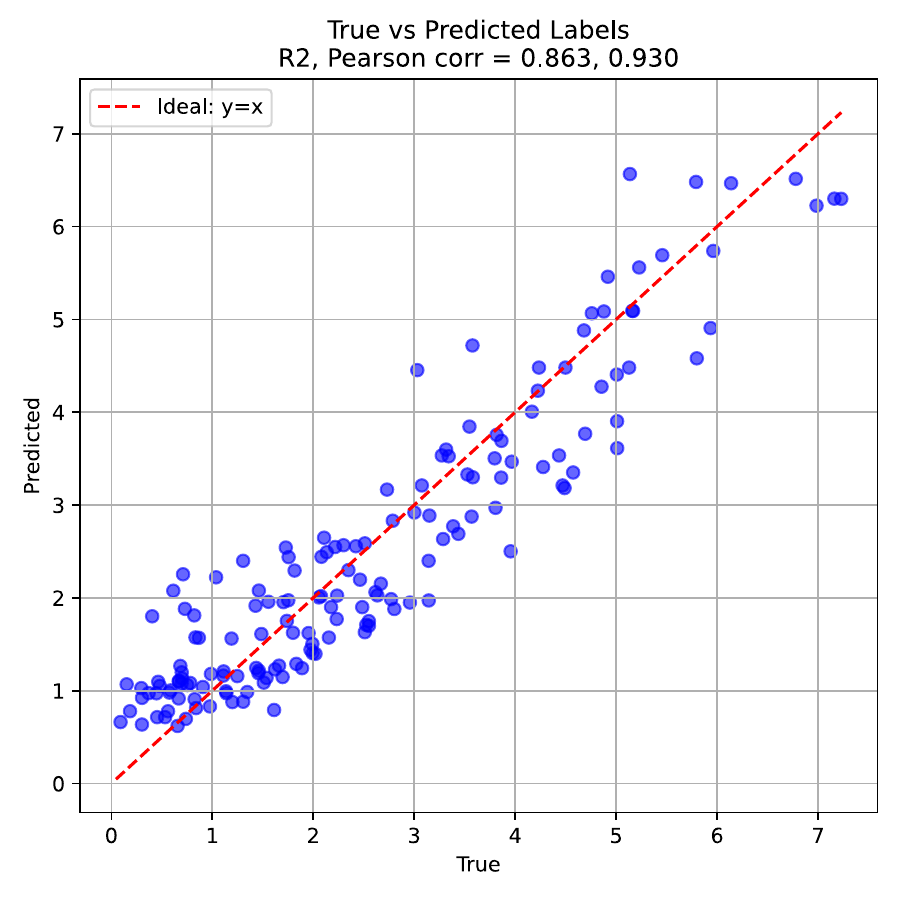}}
 \caption{\label{fig:aflow_outlier_perf_egap}
     Comparison of DL model performance metrics (R$^{2}$ and Pearson correlation coefficients) 
     (a) without and (b) with the removal of the 10 worst outliers for band gap as target from AFLOW dataset.
     }
 \end{figure}
%%===============================================================
%%===============================================================
 \begin{figure}[!ht]
 \subfloat[]{\includegraphics[width=0.47\textwidth]{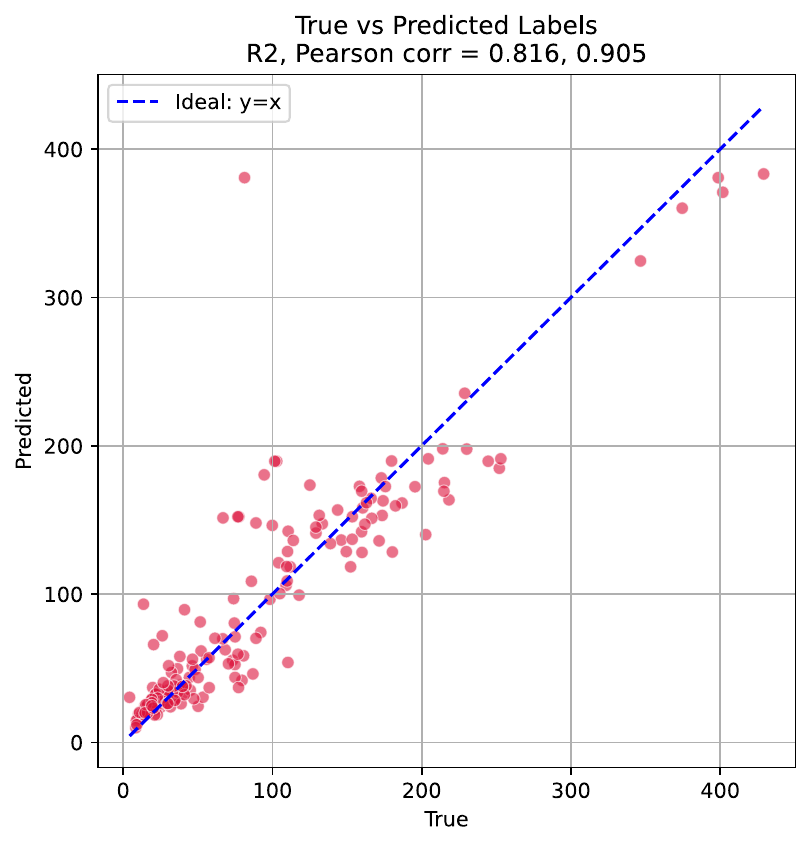}}
 \subfloat[]{\includegraphics[width=0.50\textwidth]{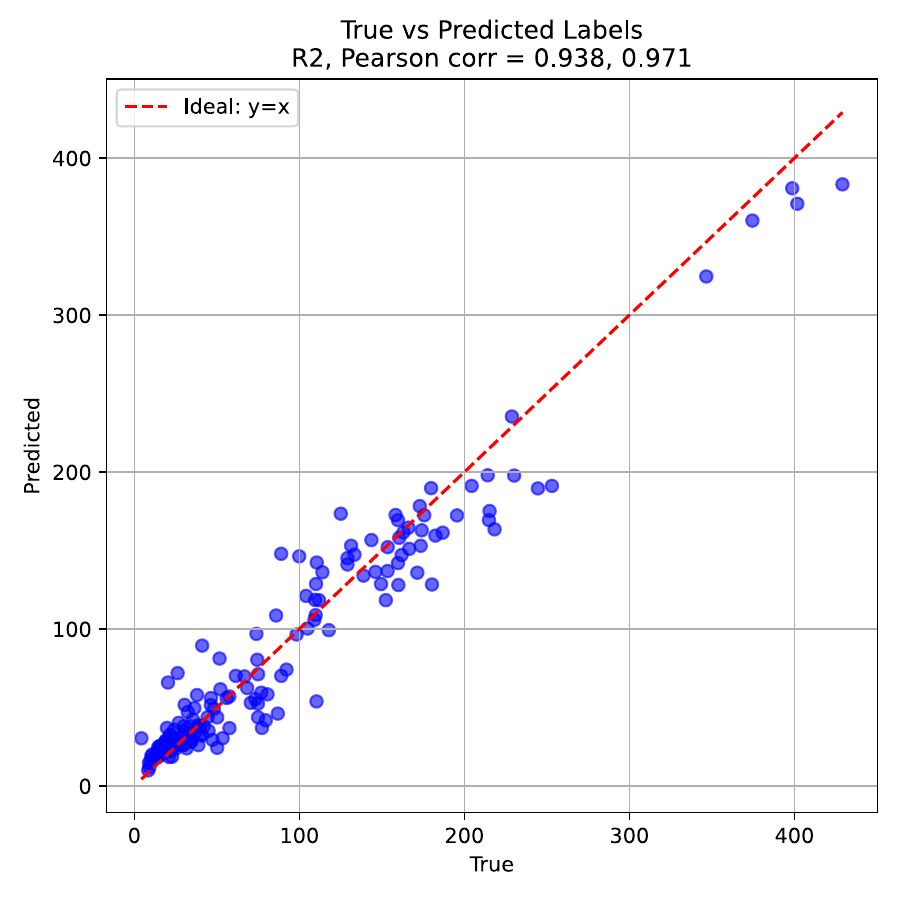}}
 \caption{\label{fig:aflow_outlier_perf_bulk}
     Comparison of DL model performance metrics (R$^{2}$ and Pearson correlation coefficients) 
     (a) without and (b) with the removal of the 10 worst outliers for bulk modulus as target from AFLOW dataset.
     }
 \end{figure}
%%===============================================================
%%===============================================================
 \begin{figure}[!ht]
 \subfloat[]{\includegraphics[width=0.47\textwidth]{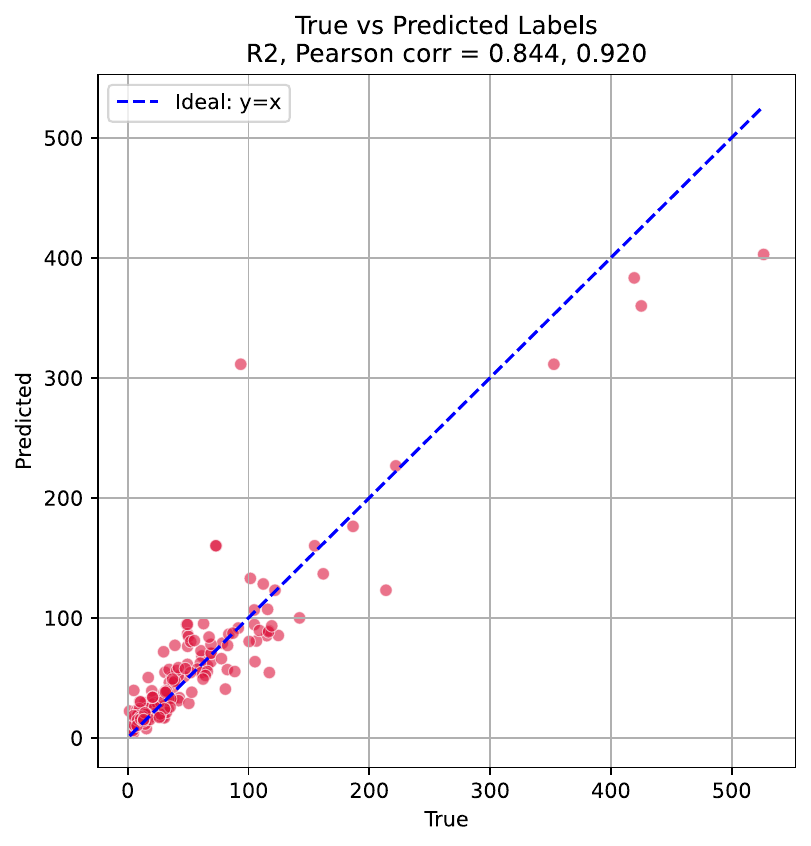}}
 \subfloat[]{\includegraphics[width=0.50\textwidth]{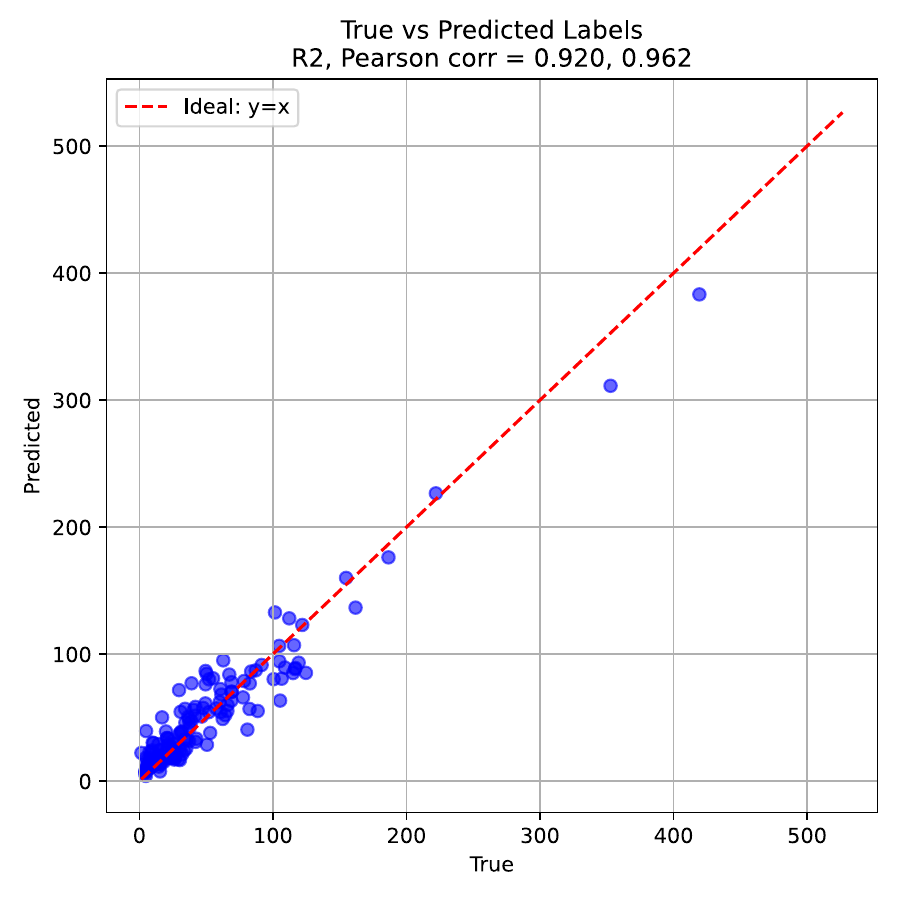}}
 \caption{\label{fig:aflow_outlier_perf_shear}
     Comparison of DL model performance metrics (R$^{2}$ and Pearson correlation coefficients) 
     (a) without and (b) with the removal of the 10 worst outliers for shear modulus as target from AFLOW dataset.
     }
 \end{figure}
%%===============================================================
%%===============================================================
%\section{Potential ternary material systems}
%%===============================================================
\begin{table*}[!ht]
\centering
\small
\caption{Information of the 14 ternary material compositions predicted; listing crystal symmetries, formula unit (Z) composition multiplier, space group and URL for procuring input geometries.}
\label{tab:ternary}

\renewcommand{\arraystretch}{1.2}

 \begin{tabularx}{\linewidth}{@{} p{2.0cm} p{2.0cm} p{2.2cm} c p{1.6cm} X @{}}
\toprule
\shortstack[l]{\textbf{Ternary}\\\textbf{system}} & 
\textbf{Composition} & 
\shortstack[l]{\textbf{Crystal}\\\textbf{symmetry}} & 
\shortstack[l]{\textbf{Formula}\\\textbf{unit (Z)}} & 
\shortstack[l]{\textbf{Space}\\\textbf{group}} & 
\textbf{Website URL} \\
\midrule

\multirow[t]{2}{*}{\textbf{B--C--N}} 
& $\mathrm{BC_2N}$ & Orthorhombic  & 1 & $Pmm2$ & \url{https://next-gen.materialsproject.org/materials/mp-629458} \\
& $\mathrm{B_2C_4N_2}$ & Orthorhombic & 2 & $P222_1$     & \url{https://next-gen.materialsproject.org/materials/mp-30148} \\
\hline

\multirow[t]{3}{*}{\textbf{Mg--Si--N}} 
& $\mathrm{Mg_4Si_4N_8}$ & Orthorhombic & 4 & $Pna2_1$ & \url{https://next-gen.materialsproject.org/materials/mp-3677} \\
& $\mathrm{Mg_2Si_2N_4}$ & Tetragonal   & 4 & $I\bar{4}2d$ & \url{https://next-gen.materialsproject.org/materials/mp-15701} \\
& $\mathrm{MgSiN_2}$ & Trigonal     & 1 & $R\bar{3}m$ & \url{https://www.ctcms.nist.gov/~knc6/jsmol/JVASP-36650.html} \\
\hline

\multirow[t]{2}{*}{\textbf{K--Mg--F}} 
& $\mathrm{KMgF_3}$ & Cubic      & 1 & $P\bar{m}3m$ & \url{https://next-gen.materialsproject.org/materials/mp-3448} \\
& $\mathrm{K_2MgF_4}$ & Tetragonal & 2 & $I4/mmm$     & \url{https://next-gen.materialsproject.org/materials/mp-31212} \\
\hline

\textbf{K--Te--F} & $\mathrm{K_4Te_4F_{20}}$ & Orthorhombic & 4 & $Pbcm$ & \url{https://next-gen.materialsproject.org/materials/mp-4648} \\
\hline

\multirow[t]{3}{*}{\textbf{K--Zn--F}} 
& $\mathrm{K_2ZnF_4}$ & Tetragonal & 2  & $I4/mmm$     & \url{https://next-gen.materialsproject.org/materials/mp-9583} \\
& $\mathrm{K_3Zn_2F_7}$ & Tetragonal & 2  & $I4/mmm$     & \url{https://next-gen.materialsproject.org/materials/mp-3125} \\
& $\mathrm{KZnF_3}$ & Cubic      & 1 & $P\bar{m}3m$ & \url{https://next-gen.materialsproject.org/materials/mp-5878} \\
\hline

\multirow[t]{2}{*}{\textbf{K--Ca--Br}} 
& $\mathrm{K_2Ca_2Br_6}$ & Orthorhombic & 4 & $Cmcm$ & \url{https://next-gen.materialsproject.org/materials/mp-998599} \\
& $\mathrm{KCaBr_3}$ & Monoclinic   & 1  & $Cm$   & \url{https://www.ctcms.nist.gov/~knc6/jsmol/JVASP-36991.html} \\
\hline

\textbf{K--Ca--Cl} & $\mathrm{KCaCl_3}$ & Monoclinic & 1 & $Cm$ & \url{https://www.ctcms.nist.gov/~knc6/jsmol/JVASP-36962.html} \\
\hline

\bottomrule

\end{tabularx}
\end{table*}

\begin{figure*}
    \includegraphics[width=0.95\linewidth,angle=0]{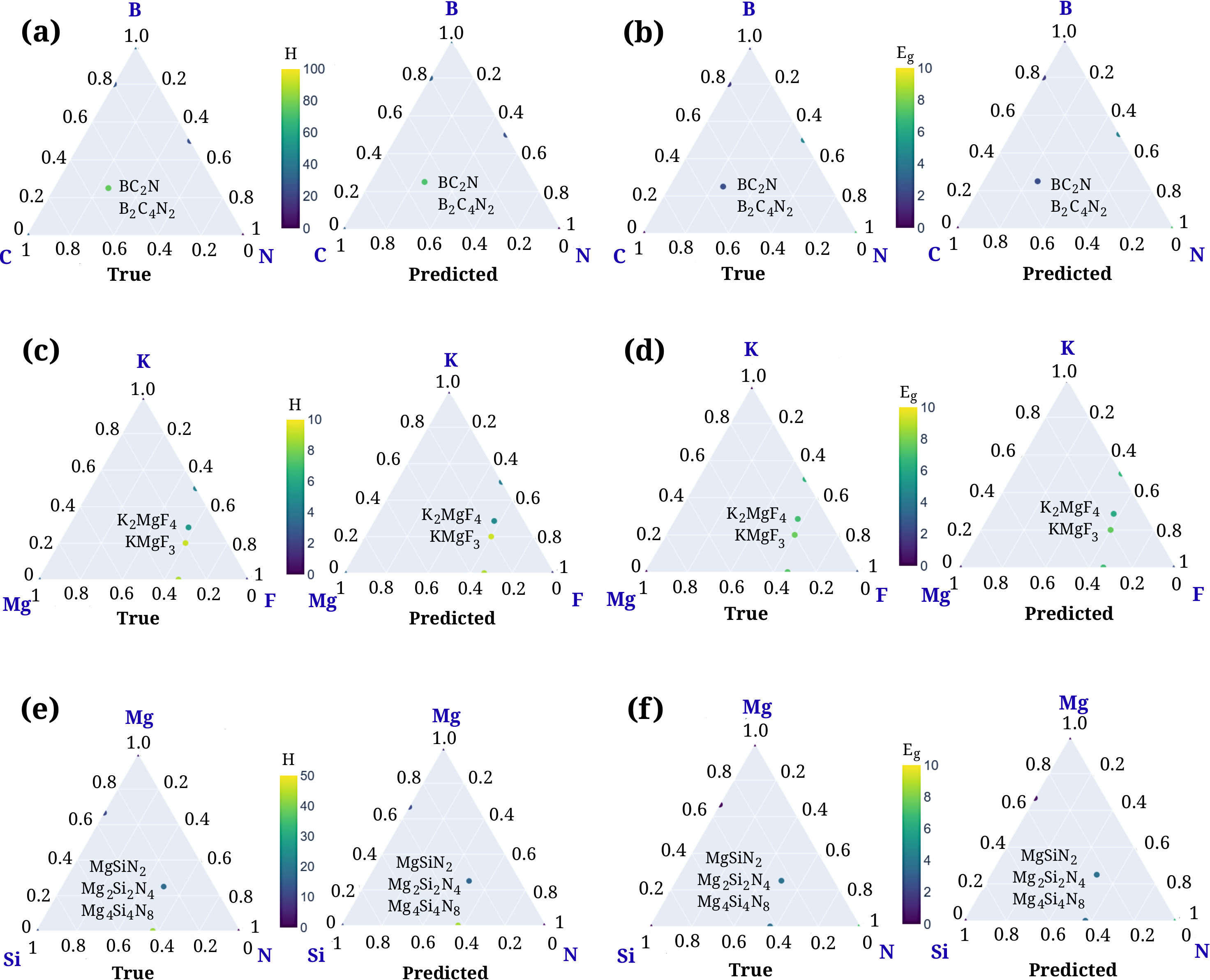}
\caption{\label{si:ternary1}
    Triangular graphs for depicting model performance. True (T) vs predicted (P) values for hardness (H/GPa) and band gap ($E_g$/eV) are plotted: (a) hardness for B-C-N, (b) band gap for B-C-N, (c) hardness for K-Mg-F, (d) band gap for K-Mg-F, (e) hardness for Mg-Si-N, and (d)  band gap for Mg-Si-N.
}
\end{figure*}

\begin{figure*}
    \includegraphics[width=0.95\linewidth,angle=0]{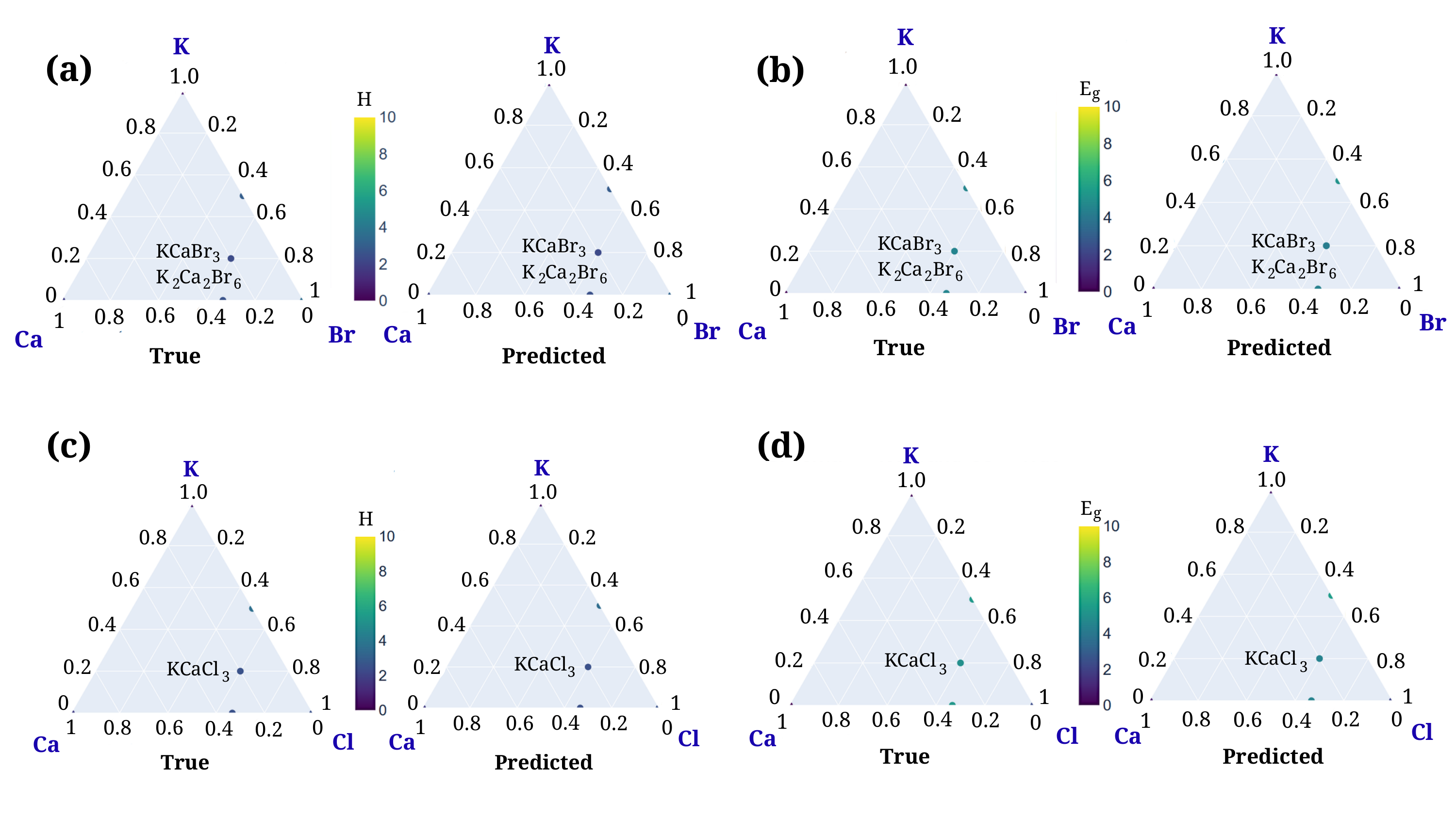}
\caption{\label{si:ternary2}
    Triangular graphs for depicting model performance for halide perovskites. True vs predicted values for hardness (H/GPa) and band gap ($E_g$/eV) are plotted: (a) hardness K-Ca-Br, (b) band gap for K-Ca-Br, (c) hardness for K-Ca-Cl, and (d) band gap for K-Ca-Cl.
}
\end{figure*}

\begin{table}[htbp]
\centering
\caption{Comparison of optimized lattice parameters ($a, b, c$, $\alpha, \beta, \gamma$) and volume ($V$) of selected materials calculated using MACE models and DFT/PBE functional.}
\label{tab:lattice_comparison}
\begin{tabular}{llccccccc}
\hline
System & Method & $a$ (\AA) & $b$ (\AA) & $c$ (\AA) & $\alpha$ ($^\circ$) & $\beta$ ($^\circ$) & $\gamma$ ($^\circ$) & $V$ (\AA$^3$) \\
\hline
$\mathrm{BC_2N}$ ($Pmm2$)
                & MACE-MP  & 2.53878 & 2.56423 & 3.64297 & 90.0 & 90.0 & 90.0 & 23.71579 \\
                & MACE-0b3 & 2.51537 & 2.53868 & 3.73557 & 90.0 & 90.0 & 90.0 & 23.85430 \\
                & DFT/PBE  & 2.53805 & 2.56728 & 3.64551 & 90.0 & 90.0 & 90.0 & 23.75372 \\

\hline
$\mathrm{B_2C_4N_2}$ ($P222_1$)
                & MACE-MP  & 3.60031 & 3.63994 & 3.58719 & 90.0 & 90.0 & 90.0 & 47.00981 \\
                & MACE-0b3 & 3.56952 & 3.72243 & 3.57907 & 90.0 & 90.0 & 90.0 & 47.55614 \\
                & DFT/PBE  & 3.60233 & 3.65139 & 3.60838 & 90.0 & 90.0 & 90.0 & 47.46287 \\
\hline
$\mathrm{Mg_4Si_4N_8}$ ($Pna2_1$)
                & MACE-MP  & 5.30774 & 6.49053 & 5.0285 & 90.0 & 90.0 & 90.0 & 173.2321 \\
                & MACE-0b3 & 5.30505 & 6.49963 & 5.03231 & 90.0 & 90.0 & 90.0 & 173.5184 \\
                & DFT/PBE  & 5.30958 & 6.49729 & 5.02843 & 90.0 & 90.0 & 90.0 & 173.4702 \\
\hline
$\mathrm{Mg_2Si_2N_4}$ ($I\bar{4}2d$)
                & MACE-MP  & 4.60973 & 4.60973 & 8.13331 & 90.0 & 90.0 & 90.0 & 172.8297 \\
                & MACE-0b3 & 4.62865 & 4.62865 & 8.07229 & 90.0 & 90.0 & 90.0 & 172.944 \\
                & DFT/PBE  & 4.62647 & 4.62647 & 8.07262 & 90.0 & 90.0 & 90.0 & 172.7882 \\
\hline
$\mathrm{MgSiN_2}$ ($R\bar{3}m$)
                & MACE-MP  & 5.21646 & 5.21646 & 5.21646 & 31.57 & 31.57 & 31.57 & 34.54 \\
                & MACE-0b3 & 5.19862 & 5.19862 & 5.19862 & 31.94 & 31.94 & 31.94 & 34.93 \\
                & DFT/PBE  & 5.15989 & 5.15989 & 5.15989 & 32.05 & 32.05 & 32.05 & 34.37 \\

\hline
$\mathrm{KMgF_3}$ ($P\bar{m}3m$)
                & MACE-MP  & 4.04933 & 4.04933 & 4.04933 & 90.0 & 90.0 & 90.0 & 66.39716 \\
                & MACE-0b3 & 4.04805 & 4.04805 & 4.04805 & 90.0 & 90.0 & 90.0 & 66.33422 \\
                & DFT/PBE  & 4.04236 & 4.04236 & 4.04236 & 90.0 & 90.0 & 90.0 & 66.05489 \\

\hline
$\mathrm{K_2MgF_4}$ ($I4/mmm$)
                & MACE-MP  & 4.03822 & 4.03822 & 13.30602 & 90.0 & 90.0 & 90.0 & 216.9842 \\
                & MACE-0b3 & 4.03159 & 4.03159 & 13.32919 & 90.0 & 90.0 & 90.0 & 216.6489 \\
                & DFT/PBE  & 4.02421 & 4.02421 & 13.29859 & 90.0 & 90.0 & 90.0 & 215.3609 \\

\hline
$\mathrm{K_4Te_4F_{20}}$ ($Pbcm$)
                & MACE-MP  & 4.88725 & 9.41185 & 11.56404 & 90.0 & 90.0 & 90.0 & 531.9235 \\
                & MACE-0b3 & 4.78485 & 9.40007 & 11.74806 & 90.0 & 90.0 & 90.0 & 528.4034 \\
                & DFT/PBE  & 4.92796 & 9.36647 & 11.53038 & 90.0 & 90.0 & 90.0 & 532.2145 \\

\hline
$\mathrm{K_2ZnF_4}$ ($I4/mmm$) 
                & MACE-MP  & 4.1491 & 4.1491 & 13.19655 & 90.0 & 90.0 & 90.0 & 227.179 \\
                & MACE-0b3 & 4.16041 & 4.16041 & 13.18796 & 90.0 & 90.0 & 90.0 & 228.2705 \\
                & DFT/PBE  & 4.12686 & 4.12686 & 13.18646 & 90.0 & 90.0 & 90.0 & 224.5783 \\

\hline
$\mathrm{K_3Zn_2F_7}$ ($I4/mmm$) 
                & MACE-MP  & 4.14657 & 4.14657 & 21.40286 & 90.0 & 90.0 & 90.0 & 368.0017 \\
                & MACE-0b3 & 4.14884 & 4.14884 & 21.40765 & 90.0 & 90.0 & 90.0 & 368.4872 \\
                & DFT/PBE  & 4.12466 & 4.12466 & 21.36413 & 90.0 & 90.0 & 90.0 & 363.4641 \\

\hline
$\mathrm{KZnF_3}$ ($P\bar{m}3m$) 
                & MACE-MP  & 4.13388 & 4.13388 & 4.13388 & 90.0 & 90.0 & 90.0 & 70.64373 \\
                & MACE-0b3 & 4.13251 & 4.13251 & 4.13251 & 90.0 & 90.0 & 90.0 & 70.57351 \\
                & DFT/PBE  & 4.11488 & 4.11488 & 4.11488 & 90.0 & 90.0 & 90.0 & 69.67413 \\

\hline
$\mathrm{K_2Ca_2Br_6}$ ($Cmcm$) 
                & MACE-MP  & 4.30426 & 14.42066 & 10.806 & 90.0 & 90.0 & 90.0 & 670.7313 \\
                & MACE-0b3 & 4.32029 & 14.25604 & 10.84927 & 90.0 & 90.0 & 90.0 & 668.209 \\
                & DFT/PBE  & 4.3023 & 14.4053 & 10.8403 & 90.0 & 90.0 & 90.0 & 671.8376 \\

\hline
$\mathrm{KCaBr_3}$ ($Cm$) 
                & MACE-MP  & 5.73354 & 5.73354 & 5.78148 & 90.0 & 90.0 & 90.0 & 190.054 \\
                & MACE-0b3 & 5.72011 & 5.72011 & 5.75022 & 90.0 & 90.0 & 90.0 & 188.143 \\
                & DFT/PBE  & 5.7366 & 5.7366 & 5.76659 & 90.0 & 90.0 & 90.0 & 189.761 \\

\hline
$\mathrm{KCaCl_3}$ ($Cm$) 
                & MACE-MP  & 5.42812 & 5.42812 & 5.47714 & 90.0 & 90.0 & 90.0 & 161.379 \\
                & MACE-0b3 & 5.43847 & 5.43847 & 5.47767 & 90.0 & 90.0 & 90.0 & 162.011 \\
                & DFT/PBE  & 5.41543 & 5.41543 & 5.44556 & 90.0 & 90.0 & 90.0 & 159.697 \\
\hline
\end{tabular}
\end{table}

\begin{figure*}
    \centering
    \includegraphics[width=0.95\linewidth, angle=0]{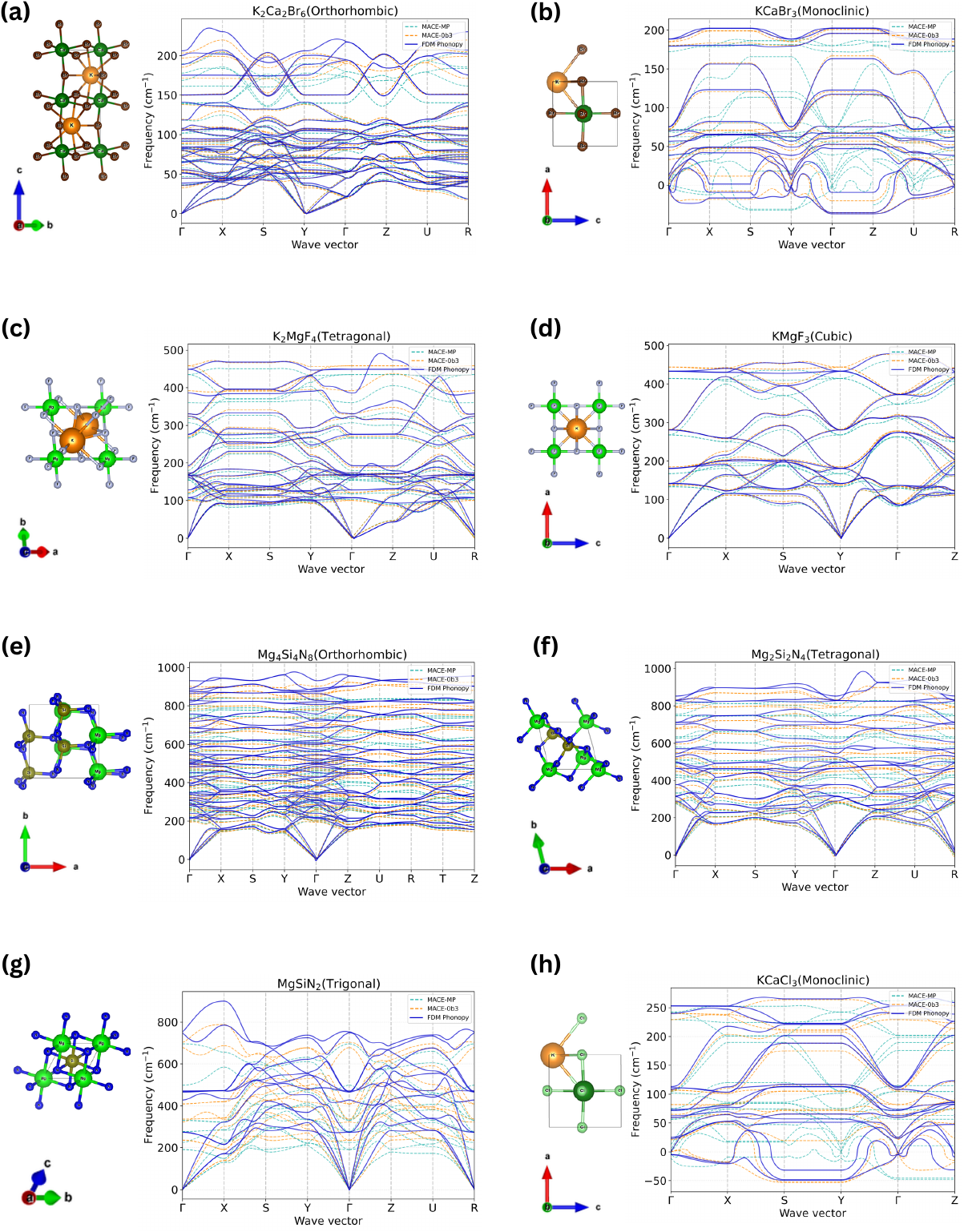}%
\caption{\label{fig:phonon_si_1}
    Phonon spectra along high-symmetry paths comparing MACE models with FDM Phonopy on $2\times2\times2$ supercell. Phonon spectra plotted for (a) $\mathrm{K_2Ca_2Br_6}$, (b) $\mathrm{KCaBr_3}$, (c) $\mathrm{K_2MgF_4}$, (d) $\mathrm{KMgF_3}$,  (e) $\mathrm{Mg_4Si_4N_8}$, (f) $\mathrm{Mg_2Si_2N_4}$, (g) $\mathrm{MgSiN_2}$ and, (h) $\mathrm{KCaCl_3}$ crystal symmetries.
}
\end{figure*}